\documentclass[logo]{nvidiatechreport}

\usepackage{graphicx} %
\usepackage[square,numbers]{natbib}

\title{HealDA v2: Scaling AI data assimilation until it outperforms its own training target}
\author[1,*]{Aayush Gupta}
\author[1]{Alberto Carpentieri}
\author[1]{Nicholas Geneva}
\author[1]{Negin Sobhani}
\author[1]{Mark Veillette}
\author[1]{Karthik Kashinath}
\author[1]{Michael S. Pritchard}
\author[1]{Noah D. Brenowitz}
\affil[1]{NVIDIA Corporation}
\affil[*]{Corresponding author: Aayush Gupta (\url{aaygupta@nvidia.com})}

\date{\today}

\usepackage{tikz}
\usetikzlibrary{arrows.meta, positioning, shapes}
\usepackage{hyperref}
\usepackage{pgfgantt}
\usepackage[ruled,vlined]{algorithm2e}
\usepackage{amsmath, amssymb}
\usepackage{enumitem}
\usepackage{siunitx}
\usepackage{xcolor}
\usepackage{float}
\usepackage{booktabs}
\usepackage{array}
\usepackage{subcaption}
\usepackage{multirow}

\usetikzlibrary{arrows.meta, positioning, shapes, decorations.pathreplacing}

\definecolor{obsCommon}{HTML}{4C78A8}
\definecolor{obsSounder}{HTML}{F58518}
\definecolor{obsConv}{HTML}{54A24B}
\definecolor{obsIdent}{HTML}{7F77DD}

\usepackage{lineno}

\begin{abstract}
AI weather forecast models now rival leading numerical weather prediction (NWP) systems in medium-range skill, yet most still depend on computationally expensive NWP data assimilation for their initial conditions, limiting how quickly new observations can inform their forecasts. HealDA v1 showed that analyses learned from observations alone could initialize independently trained AI forecast models, but its forecasts lost about 12--24 hours of effective lead time relative to ERA5 initialization. HealDA v2 scales this approach toward operationally useful initial conditions in three ways: (1) improving analysis and forecast skill through an expanded observation suite and a redesigned video data-assimilation architecture using $\approx$200 million observations over 48 hours; (2) broadening forecast-model compatibility by predicting 104 fields natively on a regular 0.25\textdegree{} grid; and (3) training directly on NNJA BUFR archives of operationally available observations. At 06/18 UTC in 2025--2026, when HealDA v2 and ERA5 have the same observation lookahead, HealDA-initialized forecasts gain over 3 hours of lead time relative to ERA5-initialized forecasts across leading AI forecast models (FourCastNet3, Aurora 1.5, and WeatherNext 2) when verified against ERA5. Verification against in situ observations with Aurora 1.5 supports the same conclusion. To our knowledge, this represents the first time a modular AI observation-to-state method has yielded end-to-end medium-range forecast skill exceeding that of ERA5-initialization across multiple independently trained AI forecast models---a milestone toward fully AI-driven weather prediction.

\end{abstract}

\begin{document}
\maketitle
\abscontent

\section{Introduction}
AI weather forecast models generally begin from a gridded estimate of the current atmosphere, the initial condition. Conventional data assimilation combines irregular satellite and in situ observations with a short-range forecast. The resulting ``analysis'' initializes a new forecast, which supplies the background for the next cycle. Producing these initial states is computationally expensive: the European Centre for Medium-Range Weather Forecasts (ECMWF) reported in 2020 that data assimilation and its supporting short forecasts required approximately 4,700 CPU node-hours per day, about one-third of the reported operational computing allocation \citep[Table~1]{bauer2020scalability}. Faster AI forecasts make the cost and latency of producing their initial states more prominent, while improvements in forecast skill increase the value of accurate initialization.

Recent work has extended AI weather prediction to the full observation-to-forecast pipeline. Aardvark Weather learns to produce global and local forecasts from observations and demonstrates end-to-end optimization for forecast skill \citep{allen2025aardvark}. FuXiWeather2 and XiChen combine learned assimilation and forecasting in cycling systems, using each forecast to supply the background for the next analysis as in NWP DA \citep{xu2026fuxiweather2,wang2025xichen}. Huracan demonstrates a similar cycling approach but with ensemble data assimilation (EDA) \citep{ni2025huracan}. AIFS-DOP instead sidesteps potential biases in analysis targets by learning medium-range forecasting directly in an observation-to-observation framework \citep{pinnington2026aifsdop}.
Our focus with HealDA \citep{gupta2026healda} is the analysis as a reusable component: we train it independently of the forecast models and assess whether it can provide skillful initial conditions for several off-the-shelf AI forecast models in a zero-shot manner.

HealDA addresses this task by learning ERA5-supervised analyses from observations without a gridded forecast background. HealDA v1 could initialize separately trained forecast models, but its forecasts lost about 12--24 hours of effective lead time relative to ERA5 initialization. Its 74-field output also omitted variables required by newer forecast models. At its coarse output resolution (HPX64, $\sim$100 km), each cell represented an average over a large area, leaving local variability and finer-scale atmospheric structure unresolved. Forecast models responded differently to this coarsening: FourCastNet3 (FCN3) was relatively insensitive, while Pangu-Weather showed unstable early steps even when initialized from ERA5 fields on HPX64 \citep{gupta2026healda}.

HealDA v2 extends this framework toward operationally useful and skillful initial conditions. It predicts 104 ERA5-aligned fields (Table~\ref{tab:v1-v2}) on a regular $0.25^\circ$ grid ($\sim$25 km). It also reduces the dependency on legacy workflows for post-processing the input observations. HealDA v1 depended on the UFS Replay pipeline to supply observation diagnostics after forecast-dependent selection, screening and thinning by NOAA's Gridpoint Statistical Interpolation (GSI) data-assimilation system \citep{gupta2026healda,noaaUfsReplay,dtcGsi2016}. HealDA v2 moves upstream to the operational observation feeds archived in NNJA BUFR \citep{noaaNnjaObs}, giving us control over input selection, screening and thinning. We further improve analysis and downstream forecast skill through an expanded observation suite and a redesigned architecture.

\Needspace{3\baselineskip}
The first architectural change is a redesign of observation encoding to encourage cross-sensor learning. Different sensors often measure related atmospheric quantities, and many sounder channels have similar physical sensitivities across instruments \citep{noaaAtmsHeritage}. A single shared tokenizer gives the model an inductive bias toward common representations of these measurements. Channel embeddings identify the measured quantity, while observation-type and platform embeddings retain source distinctions. Perceiver-style cross-attention \citep{jaegle2021perceiver} lets each pixel's internal latent representation query its assigned observation tokens and aggregate information using learned, input-dependent weights. This replaces v1's fixed averaging and upfront compression with flexible aggregation over a changing observation set. The tokens remain available to every transformer block, allowing their information to be reweighted as the pixel representation evolves.

We also extend the observation history to supply temporal context without a cycled forecast background. HealDA v1's single-image formulation struggled to benefit from additional history, motivating a video formulation with causal temporal attention. HealDA v2 processes eight 6-hour frames containing a total of $\sim$200 million observations over 48 hours, compared with $\sim$10 million over 24 hours in v1. For satellite radiances, the input spatial density used in v2 is $\sim$10 times that retained by GSI thinning. Causal temporal attention lets each analysis draw on observations from earlier frames as well as its current frame. To make this volume practical to train on, we shard each 8-frame window across 8 GPUs, distributing data loading, activation memory and computation.

\begin{table}[!b]
\centering
\small
\caption{HealDA v1 and v2. An observation is one scalar value, e.g., one sounder channel at a footprint or one reported variable at a radiosonde level. The bottom row assesses the impact on forecasts, showing the lead time at which ensemble Z500 CRPS against ERA5 first exceeds $100\,\mathrm{m^2\,s^{-2}}$ for 06/18 UTC initializations. The v1 scores are from 2022 and the v2 scores from 2025--2026. Analysis RMSE uses each version's native output grid.}
\label{tab:v1-v2}
\begin{tabular}{@{}>{\raggedright\arraybackslash}p{.25\linewidth}>{\raggedright\arraybackslash}p{.345\linewidth}>{\raggedright\arraybackslash}p{.345\linewidth}@{}}
\toprule
 & HealDA v1 & HealDA v2 \\
\midrule
Observation data & UFS Replay/GSI diagnostics & NNJA BUFR observations \\
Scalar observations & $\sim$10 million & $\sim$200 million \\
Observation history & 24 hours & 48 hours \\
Observation tokenizer & Per-sensor MLPs & Shared MLP with FiLM \\
Observation aggregation & Scatter reduction and MLP per sensor, then mean fusion & Cross-attention to tokenized observations in every block \\
Model & Single-image HPX ViT\newline 330M~params, 24~blocks, dim.~1024 & Video HPX ViT\newline 920M~params, 18~blocks, dim.~1536 \\
Decoder & Patch decoder & Mesh-to-grid decoder \\
Output & 74 fields on HPX64 ($\sim$100 km) & 104 fields on a $0.25^\circ$ grid ($\sim$25 km) \\
Forecast compatibility & Atlas, FCN3, Aurora, FengWu & All v1 models, plus Aurora 1.5 ENS and WeatherNext 2 \\
Z500 RMSE vs ERA5 & $49\,\mathrm{m^2\,s^{-2}}$ & $26\,\mathrm{m^2\,s^{-2}}$ \\
Lead time where Z500 CRPS crosses \SI{100}{\m^2\second^{-2}} & 88 hours (FCN3) & 104 hours (FCN3) / 117 hours (WN2) \\
\bottomrule
\end{tabular}
\end{table}

\begin{samepage}
We evaluate the resulting analyses through both their agreement with ERA5 and the forecasts they initialize. In all forecast experiments, we hold each forecast model fixed and vary only the initial conditions to isolate their impact on forecast skill. At 06/18 UTC in 2025--2026, when both HealDA v2 and ERA5 use observations up to 3 hours after the analysis time, HealDA v2 initialization exceeds the medium-range skill of ERA5 initialization across FCN3 \citep{bonev2025fcn3}, Aurora 1.5 \citep{weyn2026aurora15} and WeatherNext 2 \citep{alet2025fgn}. Forecast verification against in situ radiosonde and surface-station observations further corroborates these results. Together, these results show that HealDA v2 eliminates the forecast-skill gap to ERA5 initialization reported for v1 at equal observation lookahead. They demonstrate HealDA's guiding principle: improving analysis quality can improve forecast skill across multiple AI forecast models, allowing data assimilation and forecasting to advance independently.

\end{samepage}

\section{Data}\label{sec:data}
\subsection{Observation inputs}

For this version of the model, we switched from the UFS Replay observation dataset to the more comprehensive and operationally-relevant NNJA dataset \citep{Frolov2026}.
This dataset offers several advantages: it is minimally preprocessed, which makes it easier to understand and deploy operationally; nearly identical data are available in real time from NOAA; and it is available at the native higher resolution without thinning.

For satellite measurements, we favor Level 1 products to reduce the dependence on legacy processing workflows that introduce conceptual complexity, computational overhead, and may differ between data providers and forecast centers. For example, our attempts to run Healda v1 on operational feeds frequently required exploring the NOAA GSI source code to reverse engineer the pre-processing there.
Many of these pre-processing steps are tailored to the needs of traditional DA methods, such as strict observation quality control and to reduce the computational expense, which can be relaxed when using a learned approach.
Thus, our use of Level 2 product is limited to atmospheric motion vectors and scatterometer winds. Atmospheric motion vectors provide important wind constraints across atmospheric levels, although their production uses NWP forecast-background information \citep{cimssAmv} to assign a vertical location to the observed motion. These products can therefore carry upstream NWP influences into the inputs, even though HealDA v2 itself maps observations directly to an analysis without ingesting a gridded forecast background.

We obtain satellite and conventional observations from the NNJA BUFR archives \citep{noaaNnjaObs}, decode them using earth2bufr \citep{earth2bufr}, and convert them to our training-optimized Parquet format for efficient loading. We utilize all the channels of the satellite microwave sensors ATMS, AMSU-A, AMSU-B, and MHS. Compared to v1, we have added inputs from AIRS, IASI and CrIS infrared sounders. We start from the NCEP channel subset in the feeds and select 32 channels per instrument to cover different atmospheric layers and window bands. Land stations, ships, aircraft, sondes and profilers provide in situ measurements. We also assimilate Global Navigation Satellite System radio occultation (GNSS-RO) observations and satellite-derived winds.

We retain individual observations after source-specific validity checks and thinning. Satellite-sounder footprints are thinned on the HPX128 grid (about 50 km effective horizontal resolution), and atmospheric motion vectors on HPX64 (about 100 km). Our satellite radiance inputs have $\sim$10 times the spatial density retained by the GSI thinning used in the UFS Replay on its 145 km reduced grid. At inference time, low-quality satellite measurements are excluded using provider flags and dated channel denial information. Appendix~\ref{app:observations} gives the full input inventory, channel selection, screening, coordinate construction and thinning procedures.

\subsection{Training target}\label{sec:time}

To estimate an analysis at time $t_0$, HealDA v2 combines eight 6-hour observation frames. Frame $i=1-T,\ldots,0$, with $T=8$, is centered at $t_i=t_0+6i\,\mathrm{h}$ and uses observations in $[t_i-3\,\mathrm{h},\,t_i+3\,\mathrm{h}]$. Thus the full input spans $t_0-45\,\mathrm{h}$ to $t_0+3\,\mathrm{h}$. Each frame produces an analysis $x_i$, and the final analysis $x_0$ initializes the forecast.

During training, ERA5 is the target analysis at each $t_i$ \citep{hersbach2020era5}. Each target has 104 fields on a $721\times1440$ grid, selected to cover the atmospheric and surface inputs needed to initialize FCN3, Aurora 1.5 ENS and the WeatherNext 2 family. Table~\ref{tab:channels} lists these fields and their expansion from v1. We use 2000--2021 and 2023--2024 for training, 2022 for validation, and 2025--2026 for evaluation.

\subsection{Reference analyses and observation timing}\label{sec:analysis-timing}

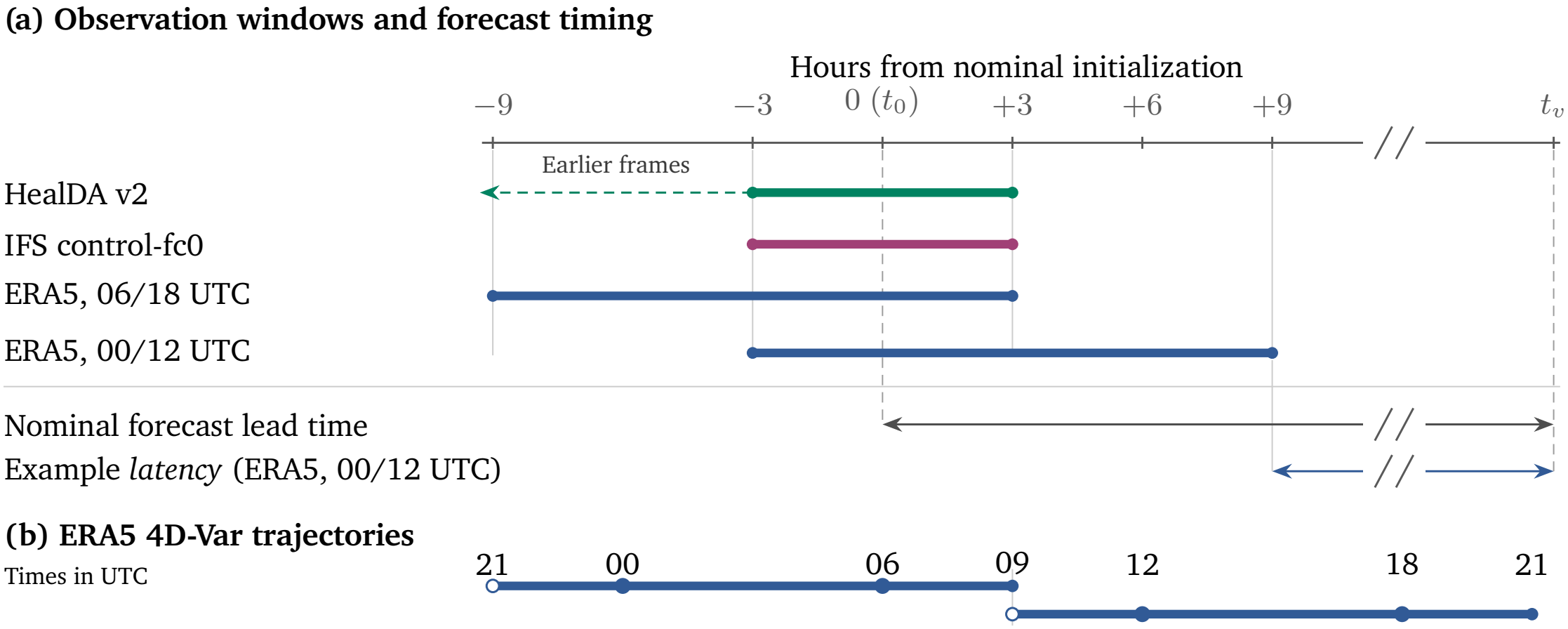
\begin{figure}[H]
\centering
\resizebox{.90\textwidth}{!}{\begin{tikzpicture}[
    x=.44cm,y=.61cm,font=\small,
    label/.style={anchor=west,inner sep=0pt},
    axis/.style={black!65,semithick},
    guide/.style={black!20,thin},
    window/.style={line width=2.5pt},
    measure/.style={<->,>=Stealth,semithick},
    break mark/.style={black!65,semithick}]
  \definecolor{healda}{HTML}{008361}
  \definecolor{era}{HTML}{315A96}
  \definecolor{ifs}{HTML}{A14076}

  \node[label] at (-20.3,6.75) {\textbf{(a) Observation windows and forecast timing}};
  \node[font=\small] at (3.1,6.00) {Hours from nominal initialization};
  \draw[axis] (-9.25,4.72) -- (11.1,4.72)
              (12.53,4.72) -- (15.65,4.72);
  \foreach \x/\name in {-9/$-9$,-3/$-3$,0/$0\;(t_0)$,3/$+3$,6/$+6$,9/$+9$,15.5/$t_v$} {
    \draw[axis] (\x,4.62) -- (\x,4.82) node[above=2pt] {\name};
  }
  \foreach \x in {-9,-3,3,9}
    \draw[guide] (\x,4.60) -- (\x,1.18);
  \draw[black!39,densely dashed] (0,4.60) -- (0,.03);
  \draw[black!39,densely dashed] (15.5,4.60) -- (15.5,-.75);

  \node[label] at (-20.3,3.89) {HealDA v2};
  \node[label] at (-20.3,2.17) {ERA5, 06/18 UTC};
  \node[label] at (-20.3,1.22) {ERA5, 00/12 UTC};
  \node[label] at (-20.3,3.03) {IFS control-fc0};
  \foreach \lo/\hi/\y/\tone in
      {-3/3/3.89/healda,-3/3/3.03/ifs,-9/3/2.17/era,-3/9/1.22/era} {
    \draw[window,\tone] (\lo,\y) -- (\hi,\y);
    \fill[\tone] (\lo,\y) circle[radius=1.7pt];
    \fill[\tone] (\hi,\y) circle[radius=1.7pt];
  }
  \draw[healda,semithick,densely dashed,->,>=Stealth]
    (-3,3.89) -- (-9.3,3.89)
    node[midway,above=2pt,font=\scriptsize,text=black!78] {Earlier frames};

  \draw[guide] (-20.3,.66) -- (15.65,.66);
  \draw[guide] (9,1.10) -- (9,-.75);
  \node[label] at (-20.3,.03) {Nominal forecast lead time};
  \node[label] at (-20.3,-.75) {Example \textit{latency} (ERA5, 00/12 UTC)};
  \draw[measure,black!70] (0,.03) -- (15.5,.03);
  \draw[measure,era] (9,-.75) -- (15.5,-.75);
  \foreach \y in {4.72,.03,-.75} {
    \fill[white] (11.1,\y-.31) rectangle (12.53,\y+.31);
    \draw[break mark] (11.37,\y-.27) -- (11.77,\y+.27)
                      (11.86,\y-.27) -- (12.26,\y+.27);
  }

  \node[label] at (-20.3,-1.84) {\textbf{(b) ERA5 4D-Var trajectories}};
  \node[label,font=\scriptsize] at (-20.3,-2.49) {Times in UTC};
  \draw[guide] (3,-2.38) -- (3,-3.32);
  \foreach \x/\clock in {-9/21,-6/00,0/06,3/09,6/12,12/18,15/21}
    \node[above,inner sep=2pt] at (\x,-2.60) {\clock};
  \foreach \lo/\hi/\y/\first/\second in {-9/3/-2.66/-6/0,3/15/-3.13/6/12} {
    \draw[window,era] (\lo,\y) -- (\hi,\y);
    \draw[era,fill=white,semithick] (\lo,\y) circle[radius=1.8pt];
    \fill[era] (\hi,\y) circle[radius=1.8pt];
    \fill[era] (\first,\y) circle[radius=2.3pt];
    \fill[era] (\second,\y) circle[radius=2.3pt];
  }
\end{tikzpicture}}
\caption{(a) Observation windows and forecast timing. The nominal initialization time is $t_0$, and the forecast valid time is $t_v$. The green arrow indicates earlier observation frames in HealDA v2's 48-hour input. For IFS control-fc0, we use a nominal 3-hour observation lookahead. (b) ERA5's 00 and 06 UTC analyses lie on the same 12-hour 4D-Var trajectory, as do the 12 and 18 UTC analyses. Open and filled endpoints indicate excluded and included window boundaries, respectively.}
\label{fig:observation-timing}
\end{figure}

ERA5 is our primary baseline for forecast initialization. It is ECMWF's widely used global reanalysis, produced with a fixed IFS cycle (41r2, operational in 2016) \citep{hersbach2020era5}. We also use ERA5 as the training target and the gridded verification reference. ERA5 uses 12-hour 4D-Var windows (Figure~\hyperref[fig:observation-timing]{\ref*{fig:observation-timing}b}), with the 00 and 06 UTC atmospheric analyses on the same 21--09 UTC trajectory, and the 12 and 18 UTC analyses sharing the 09--21 UTC trajectory \citep[Table~2 and Section~2.1]{hersbach2020era5}. Thus, ERA5's observation lookahead varies with the analysis time: up to 9 hours at 00/12 UTC and up to 3 hours at 06/18 UTC.

We also initialize forecasts from IFS control-fc0, the step-zero output of ECMWF's operational control forecast (Appendix~\ref{app:reference-analyses}). These fields reflect nearly a decade of advances in forecast modeling and data assimilation since the 2016 IFS cycle that produced ERA5. Its historical early-delivery window spans $-3$ to $+3$ h. More recent versions of IFS use continuous data assimilation (CoDA), which lets ECMWF incorporate newly arrived observations while the analysis is running \citep{lean2019continuousDA}, with observations accepted until $+4$ h 25 min in their 00/12 UTC cycle \citep{ecmwfAnalysisCyclingGuide}. We use $+3$ h as the IFS comparison reference for both cycle groups because the effective lookahead at 06/18 UTC is uncertain.

Our primary comparison uses 06/18 UTC initializations so that HealDA v2, IFS control-fc0, and ERA5 have a common nominal observation lookahead of 3 hours.

Forecast lead time is $t_v-t_0$, the time from nominal initialization to forecast valid time. To account for differences in observation lookahead, we define \emph{latency} as the time from the end of the observation window to $t_v$ and use it to compare when forecasts reach a common error threshold in Figures~\ref{fig:crossing} and \ref{fig:hourly-cutoff}. For both HealDA v2 and IFS, this measure excludes the time needed to receive reports, run assimilation and forecasting, and disseminate the results. We note that our retrospective HealDA v2 runs use archived NNJA observations, including reports from NCEP's Global Data Assimilation System (GDAS). GDAS uses observations taken within 3 hours of the analysis time and allows an additional 3 hours after that window closes for late reports to arrive, giving a nominal receipt cutoff 6 hours after the analysis time \citep{ncepGdasCutoff}.
Nevertheless for comparisons it is fair to consider the observation look-ahead of HealDA as +3 hours. An operational AI system could in principle use lower-latency feeds to ingest reports as they arrive rather than waiting for the GDAS collection to close.
\section{Methods}\label{sec:model}

\subsection{Overall Structure}

Like its predecessor, HealDA v2 combines an irregular point cloud of observations into an atmospheric state using a fixed grid of spatial latents. The observations retain their individual values, locations and metadata, while each latent represents an HPX64 cell at one frame time. This separates the heterogeneous observation set from the spatial representation on which the model estimates the atmosphere. Geography and time-dependent features initialize the latents. In a change from v1, a shared tokenizer encodes each observation separately.

\begin{figure}[!t]
\centering
\includegraphics[width=\textwidth]{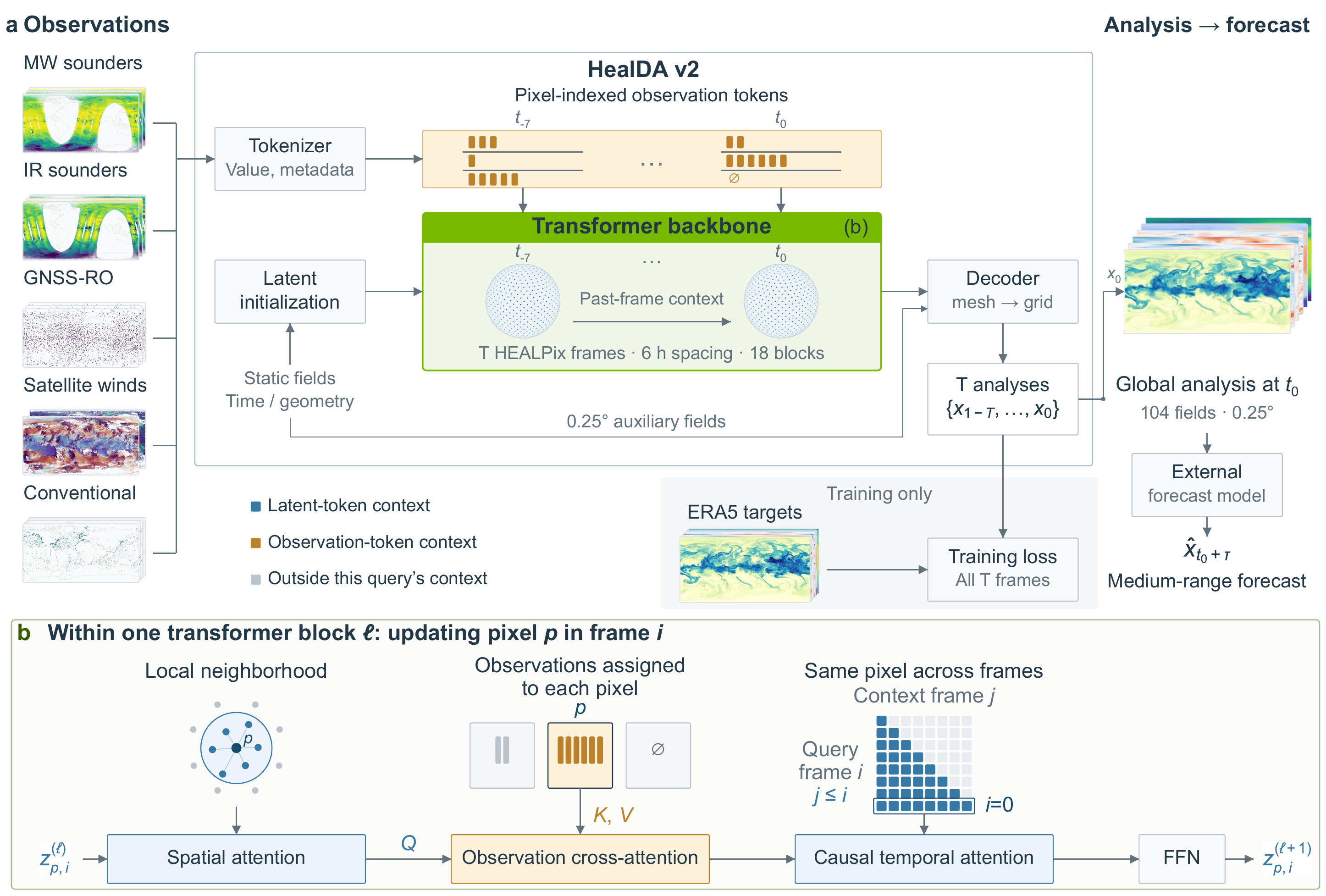}
\caption{HealDA v2 from observations to forecast initialization. (a) A shared tokenizer preserves individual observations in pixel-indexed sets. Auxiliary fields and positional embeddings initialize the pixel latents. Eighteen transformer blocks process $T=8$ 6-hour frames, indexed by $i=1-T,\ldots,0$ at $t_i=t_0+6i\,\mathrm{h}$. The mesh-to-grid decoder returns analyses $\{x_{1-T},\ldots,x_0\}$. The final analysis $x_0$ initializes an external forecast model. ERA5 supervises every frame during training. (b) In block $\ell$, latent $z_{p,i}^{(\ell)}$ attends to neighboring pixels, observations assigned to pixel $p$, and the same pixel in frames $j\le i$ before the feedforward update. The gray observation sets are excluded from this pixel's observation cross-attention and are assigned to other pixels.}
\label{fig:model}
\end{figure}

A sequence of transformer blocks updates the latents through spatial attention between neighboring cells, cross-attention to the observations assigned to each cell, and causal temporal attention across frames. The observation tokens are reused in every transformer block, with separate attention projections per block. A mesh-to-grid decoder converts the final HPX64 latent representation to 104 analysis fields on the regular $0.25^\circ$ grid (Figure~\ref{fig:model}). ERA5 supervises every frame during training, and the final analysis initializes an independently trained forecast model.

\Needspace{9\baselineskip}
\subsection{Geographic and temporal conditioning}
In order to infer the atmospheric state from measurements, HealDA requires information about where and when observations were taken. Terrain and land properties shape local conditions, while season, time of day and solar illumination describe the changing environment. We supply these known quantities directly when initializing the pixel latents, so the model can learn location- and time-dependent atmospheric structure without also having to recover the conditioning inputs from observations.

The initial spatial representation combines 76 conditioning channels (Table~\ref{tab:conditioning}). We bilinearly interpolate static terrain and land fields onto HEALPix level 8 (HPX256) \citep{gorski2005healpix} and evaluate Cartesian position, time-of-day, day-of-year and solar-illumination features on the same grid. A $4\times4$ convolution with stride 4 combines each nonoverlapping patch of 16 HPX256 cells into one HPX64 latent. In HEALPix NEST order, this operation is a learned linear projection of the patch.

We add a separate learned positional embedding for each HPX64 cell to this projected representation. Each frame then has $N_{\mathrm{pix}}=12\cdot64^2=49{,}152$ latents of width $d=1536$ (12 heads of width 128 for spatial and temporal attention), at fixed spatial locations where the backbone incorporates observation information. We write $z_{p,i}^{(\ell)}$ for the latent at pixel $p$ and frame $i$ entering block $\ell$.

\subsection{Observation tokenization}

At each pixel, observations differ in number, quality and what they measure. We encode each scalar observation separately, retaining its value, location, time, source identity and metadata. Binning to an HPX64 cell determines which latent can attend to that observation token. Preserving the tokens lets later layers distinguish measurements within the cell. This is in contrast to HealDA v1, which averaged embeddings within pixel, platform and channel bins before spatial processing \citep{gupta2026healda}.
A shared tokenizer that can learn across instruments is also used, since different sensors can provide related information. For instance, some ATMS, AMSU-A and MHS channels have related temperature and humidity sensitivities \citep{noaaAtmsHeritage}. The advantages of a shared tokenizer in the design of HealDA v2 were partly motivated by v1's sensitivity to sensor dropout in development tests.

\begin{figure}[!t]
\centering
\resizebox{\textwidth}{!}{%
\begin{tikzpicture}[x=0.62cm, y=0.62cm,
    note/.style={font=\scriptsize, anchor=west, inner sep=1pt},
    ex/.style={font=\scriptsize, anchor=west, inner sep=1pt, text=black!55},
    hdr/.style={font=\tiny\ttfamily, text=black!55},
    fam/.style={decorate, decoration={brace, amplitude=4pt}, line width=0.6pt},
  ]
  \def\kF{F}\def\kD{D}\def\kO{O}\def\kE{E}
  \def\lx{16.6}  %

  \foreach \r/\s/\w/\fam/\t/\kind/\lab in {
      0/0/4/obsCommon/35/F/{local solar time},
      1/4/2/obsCommon/35/D/{time from analysis, days},
      2/6/2/obsCommon/35/F/{time from analysis},
      3/8/2/obsCommon/35/F/{latitude},
      4/10/6/obsSounder/35/F/{scan angle},
      5/16/8/obsSounder/35/F/{satellite zenith angle},
      6/24/6/obsSounder/35/F/{solar zenith angle},
      7/30/10/obsConv/35/F/{height},
      8/40/10/obsConv/35/F/{pressure},
      9/50/2/obsCommon/35/O/{offset from HPX64 cell center},
      10/52/2/obsCommon/35/F/{longitude},
      11/54/4/obsIdent/30/E/{observation type},
      12/58/16/obsIdent/30/E/{channel},
      13/74/8/obsIdent/30/E/{platform}}{
    \pgfmathtruncatemacro{\last}{\w-1}
    \pgfmathtruncatemacro{\K}{\w/2}
    \foreach \j in {0,...,\last}{
      \fill[\fam!\t] (\j,-\r) rectangle (\j+1,-\r-1);
      \draw[white, line width=0.6pt] (\j,-\r) rectangle (\j+1,-\r-1);
      \ifx\kind\kF
        \pgfmathtruncatemacro{\k}{\j<\K ? \j+1 : \j-\K+1}
        \ifnum\j<\K \def\sym{s}\else\def\sym{c}\fi
        \node[font=\footnotesize] at (\j+0.5,-\r-0.5) {$\sym_{\k}$};
      \fi
      \ifx\kind\kD
        \node[font=\scriptsize] at (\j+0.5,-\r-0.5) {\ifnum\j=0 $\Delta t$\else $\Delta t^{2}$\fi};
      \fi
      \ifx\kind\kO
        \node[font=\footnotesize] at (\j+0.5,-\r-0.5) {\ifnum\j=0 $\delta x$\else $\delta y$\fi};
      \fi
      \ifx\kind\kE
        \pgfmathtruncatemacro{\k}{\j+1}
        \node[font=\footnotesize, text=black!70] at (\j+0.5,-\r-0.5) {$e_{\k}$};
      \fi
    }
    \draw[line width=0.9pt] (0,-\r) rectangle (\w,-\r-1);
    \node[hdr, anchor=east] at (-0.15,-\r-0.5) {\s};
    \node[note] at (\lx,-\r-0.5) {\lab};
  }

  \foreach \c in {0,...,15} \node[hdr] at (\c+0.5,0.35) {+\c};
  \node[hdr, anchor=east] at (-0.15,0.35) {offset};

  \node[ex] at (\lx+4.3,-11.5) {e.g.\ radiosonde, aircraft, buoy, satellite wind};
  \node[ex] at (\lx+4.3,-12.5) {e.g.\ ATMS ch.\,7, $T$ in 500\,hPa bin};
  \node[ex] at (\lx+4.3,-13.5) {e.g.\ NOAA-20, MetOp-B, Aqua};

  \foreach \a/\b/\txt in {0/4/{common},
                          4/7/{sounder geometry\\[-1pt]\textcolor{black!50}{0 for conventional}},
                          7/9/{vertical coord.\\[-1pt]\textcolor{black!50}{0 for sounders}},
                          9/11/{common},
                          11/14/{learned\\[-1pt]embeddings}}
    \draw[fam] (-1.4,-\b+0.08) -- (-1.4,-\a-0.08)
      node[midway, left=5pt, font=\scriptsize, align=right] {\txt};
  \draw[fam] (-5.6,-11+0.08) -- (-5.6,-0.08)  node[midway, left=5pt, font=\small] {$m_o$};
  \draw[fam] (-5.6,-14+0.08) -- (-5.6,-11-0.08) node[midway, left=5pt, font=\small] {$u_o$};

  \node[note] at (0,-14.8)
    {$s_k=\sin(kx)$,\ $c_k=\cos(kx)$ of the field's normalized value $x$;\quad
     $e_j$: component of a learned embedding};
\end{tikzpicture}%
}
\caption{Metadata input $\mathbf{c}_o=[m_o, u_o]$ of the observation tokenizer, one field per row.
The left column gives each field's offset in $c_o$. The metadata $m_o$ (54 components)
holds Fourier and raw features, and the sounder-geometry and vertical-coordinate blocks
are zero for the other observation family. Eastward ($\delta x$) and northward ($\delta y$) offsets from the HPX64 cell center are scaled by cell size.
For metadata encoding, we use ``conventional'' to group all observations which provide a vertical coordinate information, including in-situ, GNSS-RO and satellite winds. For these, 0 is inserted in all the sounder geometry slots. Likewise, the vertical coordinate slots are set to 0 for microwave and infrared.
The learned embeddings $u_o$ identify the observation type, channel and platform.
For in situ observations and satellite winds, channel identity combines the measured variable ($u$, $v$, $t$ or $q$) with the nearest of 13 pressure levels, giving $13\times4=52$ variable--level channels. GNSS-RO bending angles use another 13 pressure-binned channels, and surface pressure uses a single channel.
Each satellite sounder channel has its own learned channel embedding.  The pressure levels are listed in Table~\ref{tab:channels}. Learned platform embeddings distinguish individual satellites for microwave and infrared observations. Observation-type embeddings distinguish sources such as radiosondes and buoys, as well as GNSS-RO and satellite-wind products.
}
\label{fig:obs-metadata}
\end{figure}
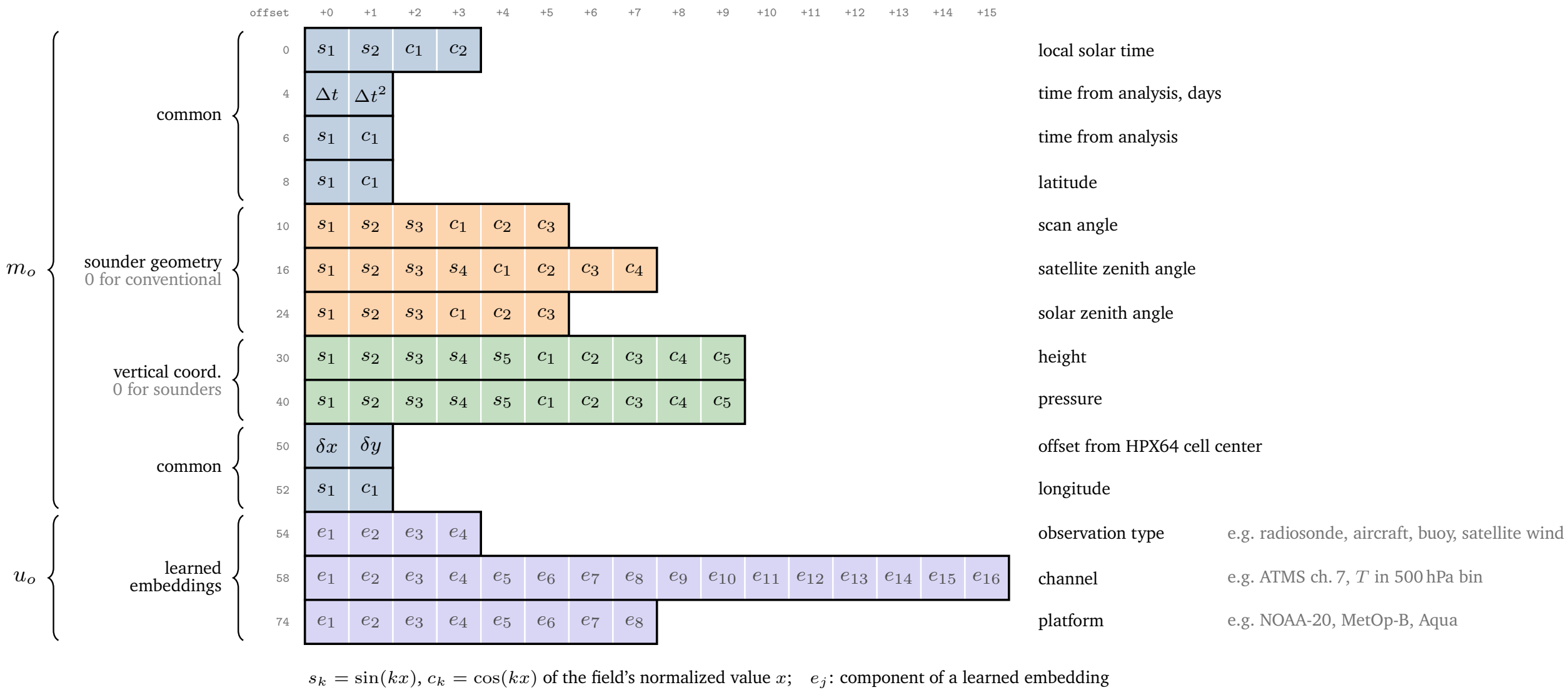

In this new architecture, each observation indexed by $o$ is represented by a tuple $(y_o, \mathbf{c}_o)$.
The observation value itself is provided as a normalized scalar value $y_o \in \mathbb{R}$.
The metadata about the observation is encoded in a single 82-dimensional vector $\mathbf{c}_o$ whose structure is shown in Figure \ref{fig:obs-metadata}.
Because millions of observations are processed, care must be taken to keep these inputs low-dimensional to reduce the memory use in training.
A shared two-layer conditioning network maps $\mathbf{c}_o$ to 32-dimensional scale and offset vectors, $\alpha_o$ and $\beta_o$. FiLM-style modulation \citep{perez2018film} applies them directly to the scalar measurement as $e_o=\alpha_o y_o+\beta_o$. Thus every component can carry the measurement through $\alpha_o y_o$, with its scale and offset conditioned on what was measured and where. We found this form gave lower validation error than the earlier concatenation/MLP tokenizer, which copied the observation value into one component and used an MLP for the others.

The metadata $\mathbf{c}_o$ consists of computed features $\mathbf{m}_o$ shared by all observations related to the measurement satellite geometry, vertical location, absolute horizontal location, the relative timing within the frame, and spatial offset within an HPX64 pixel.
Learned embeddings $\mathbf{u}_o$ are concatenated to the computed features and tuned as part of the training. Separate embeddings are used for the observation type, platform id, and a uniquely assigned channel id.  For more information see the caption of Figure \ref{fig:obs-metadata}.

This structure of $\mathbf{c}_o$ is intended to enable fine-tuning on new observation streams. The features $\mathbf{m}_o$ are universal features that can be computed for any measurement. In theory, any of the slots devoted to the learned embeddings could theoretically be repurposed to encode new features of an existing observation type (e.g. new channel, platform ids, quality control flags, sensor information). However, in practice we caution that this has not been directly tested. While this metadata format in principle is flexible and the only unique parameters for an individual sensor stream are the 28 learned embeddings, it is likely that the downstream network has become adapted to certain sensors more than others (cf. Figure \ref{fig:obs-denial}).

\subsection{Transformer backbone}
Ultimately, the backbone combines three sources of information needed to estimate the state: observations available locally, the surrounding atmospheric structure, and earlier states at the same location. Each of its 18 blocks applies these three attention updates in sequence, followed by a feedforward update:
\begin{enumerate}
    \item Spatial self-attention mixes nearby pixel latents within each frame.
    \item Observation cross-attention aggregates information from tokenized observations assigned to each cell.
    \item Causal temporal attention carries information from earlier frames forward in time.
    \item A feedforward MLP processes each latent after the attention updates.
\end{enumerate}

Each of the above four updates is elaborated below, and uses DiT-style adaptive layer normalization \citep{peebles2023dit}, with a learned embedding that shifts and scales the normalized input and gates the residual update. Although the deterministic model uses a constant zero noise label, we retain this learned modulation because it improved convergence, as in HealDA v1 \citep{gupta2026healda}.

\subsubsection{Local spatial self-attention}
A pixel needs information from its surroundings, but global self-attention across all $N_{\mathrm{pix}}=49{,}152$ latents per frame is too slow for efficient training. Local attention limits this exchange to nearby cells, using a locality prior analogous to covariance localization in data assimilation \citep{gaspari1999correlation}. A Haversine-distance mask lets each pixel attend to HPX64 cell centers within a great-circle radius of $14^\circ$ (about 1,560 km); this neighborhood is fixed across frames and blocks.

The full analysis also requires relationships across larger distances. Successive blocks pass information from one neighborhood to the next, expanding the receptive field beyond the observations directly accessible to any single pixel. The 18-block stack therefore gives each pixel a global receptive field while retaining local attention within each block.

Our spatial attention uses RMS normalization without learned affine scale and shift of queries and keys for training stability \citep{zhang2019rmsnorm}. This change prevents the divergence of the queries and keys in the softmax computation of multi-head attention and has been found to stabilize lower-precision bfloat16 training in other transformers trained on atmospheric data \citep{Hu2026}. We implement the masked operation with PyTorch FlexAttention \citep{guessous2024flexattention}. HEALPix NEST order uses Morton (Z-order) indexing within each base face \citep{gorski2005healpix}, grouping nearby cells in memory. This concentrates local interactions into attention tiles and helps FlexAttention skip tiles that are fully masked.

\subsubsection{Observation cross-attention}
Observation cross-attention lets each pixel latent extract information from a heterogeneous set of observations. Each 6-hour frame contains $\sim$25 million observations, which must be incorporated into $\sim$50,000 spatial latents. Letting every pixel attend to every observation would require $\sim$1.2 trillion pixel--observation interactions per frame, making global cross-attention prohibitively expensive for training. Following a Perceiver-style design \citep{jaegle2021perceiver}, pixel latents query observation tokens, but we restrict each query to observations in its own HPX64 cell and time frame. We handle information exchange across cells and frames separately through spatial and temporal attention.

To keep observation-side activation memory manageable, each observation token has only 32 components, compared with $d=1536$ for a pixel latent. Initial experiments favored more query heads, with gains leveling off near 64. For the $\sim$25 million observations in one frame, giving all 64 query heads separate keys and values of width 32 would produce $\sim$102 billion elements per block, requiring $\sim$205 GB in bfloat16 if materialized. We thus use grouped-query attention (GQA) \citep{ainslie2023gqa}: 64 query heads of width 32 share two key/value heads, reducing this representation size by a factor of 32. GQA gives each pixel many distinct ways to query its observations while keeping the observation-side representations small.

We tokenize the observations once per forward pass and share the resulting representations across all transformer blocks. Each block has its own query, key, value and output projections, so the same observations can be combined differently as the state estimate evolves. We find that restricting observation cross-attention to fewer blocks generally increases validation loss, so we retain it in every block.

Before attention, each $d=1536$ pixel latent is projected to $64\times32=2048$ query components, arranged into 64 heads. The head outputs are concatenated and projected back to 1536 dimensions so the update can be added to the residual stream.

For pixel $p$ in frame $i$, let $\mathcal O$ denote the observations it can access directly. Information from other cells enters through the preceding spatial updates. With pixel latent $z\in\mathbb{R}^{d}$ and tokens $e_o\in\mathbb{R}^{32}$, query head $h$ forms a weighted combination of this cell's observations using key/value group $g$:
\begin{equation}
\begin{aligned}
q_h &= Q_hz, & k_o&=K_ge_o, & v_o&=V_ge_o,\\
s_o&=q_h^{\mathsf T}k_o/\sqrt{D_{\rm obs}}, &
a_o&=\frac{\exp(s_o)}{\sum_{o'\in\mathcal O}\exp(s_{o'})}, &
c_h&=\sum_{o\in\mathcal O}a_o v_o.
\end{aligned}
\label{eq:obsattn}
\end{equation}
Here $D_{\rm obs}=32$ is the head width. Query heads 1--32 use key/value group 1, and heads 33--64 use group 2.
The final output of the head is given by $c_h$.
An empty observation set produces no update.
A custom kernel further reduces memory use and accelerates computation by fusing key/value projection with attention (Appendix~\ref{app:implementation}).

\subsubsection{Causal temporal attention}
Earlier observations can help interpret the current measurements and constrain how the atmospheric state has evolved. Temporal attention makes this history available by connecting a pixel latent to the states at the same location in its own and earlier frames. A causal mask prevents access to later frames, so information moves forward through the sequence as new observations enter.

Supervising every frame trains these connections as well as the individual analyses. An earlier representation receives gradients from its own decoded analysis and, through temporal attention, from later analyses that use it. It is therefore trained to remain useful as the sequence advances, coupling state estimation to learned temporal evolution in the latent states. This training signal comes from the analysis losses, without an explicit forecast-model loss.

Temporal attention operates across the $T$ frames, independently at each spatial pixel. Let $z_i\in\mathbb R^d$ be the pixel latent at frame $i=1-T,\ldots,0$. For each head, projections $Q$, $K$ and $V$ map this latent to vectors of width $D_{\rm time}$. Rotary position encoding (RoPE) \citep{su2021roformer} supplies frame position to the queries and keys:
\begin{equation}
 q_i=\operatorname{RoPE}_i(Qz_i),\quad k_i=\operatorname{RoPE}_i(Kz_i),\quad v_i=Vz_i,\quad
 u_i=\sum_{j=1-T}^{i}\frac{q_i^{\mathsf T}k_j}{\sqrt{D_{\rm time}}}v_j .
 \label{eq:temporal}
\end{equation}
The head output $u_i$ is a signed sum of current and earlier values. Note that we use linear attention here instead of softmax dot-product attention. In early experiments we found that the linear attention achieved a lower loss. That said, it is worth noting that full nonlinear attention is computationally feasible since this calculation only involves $T$ frames. We emphasize that the final frame can use all eight frames of the 48-hour history, while earlier frames use only the history available to them. This means that the model is trained with 1-8 frames of observation context, so in principle it can be evaluated with fewer frames of observation context without causing a distribution shift (see Appendix~\ref{app:time-context} for how analysis skill varies with context length). However, we of course encourage using the longest window we trained with ($T=8$) and using the final frame as an initial condition for forecast models.

\subsection{Mesh-to-grid decoder}

The forecast models require regular $0.25^\circ$ fields, so the decoder must turn the HPX64 atmospheric representation into estimates at each target-grid point. It combines an interpolated latent path with a learned correction from nearby mesh nodes. Each HPX64 latent expands into four HPX128 child nodes of width 384, whose features are bilinearly interpolated to the target point. We then add a projection of the same auxiliary input channels (Table~\ref{tab:conditioning}), now supplied directly at the output grid locations. Static maps retain their native resolution, and calendar and geometry features are evaluated at each target point, preserving conditioning information that would be lost by interpolating it from the HPX256 input.

A mesh-to-grid message-passing step based on GraphCast \citep{lam2023graphcast} learns the residual correction from the four nearest HPX128 nodes, selected geometrically with $k$-nearest neighbors ($k=4$). The correction depends on each node's position relative to the target: node--target edges carry east, north and up displacement in the target's local frame, together with chord distance. A final projection produces the 104 fields. During training the residual branch is initialized to zero, which makes interpolation and target-grid conditioning the initial decoder path, from which the model learns the additional correction.

\subsection{Training}\label{sec:training}

As in HealDA v1, we train HealDA v2 to emulate ERA5 analyses from observations using a regression objective, giving a deterministic model. We predict full fields except for total column water (\texttt{tcw}; Appendix~\ref{app:fields}) and z-score each target channel separately. All eight frames contribute equally to the loss.

Let $\Delta_{icg}$ be the prediction error in z-scored units for frame $i$, channel $c$, and grid point $g$ on the $0.25^\circ$ grid. We use the Huber loss $\rho_\delta(\Delta)=\tfrac12\Delta^2$ for $|\Delta|\leq\delta$ and $\rho_\delta(\Delta)=\delta(|\Delta|-\tfrac12\delta)$ otherwise, with $\delta=0.1$. This limits the influence of large errors, for which the loss grows linearly. For each frame and channel, we average the loss over valid grid points using cosine-latitude weights.
\begin{equation}
 {\cal L}=\frac{1}{TC}\sum_{i=1-T}^{0}\sum_{c=1}^{C}w_c
 \frac{\sum_g M_{cg}\cos(\phi_g)\,
 \rho_{0.1}(\Delta_{icg})}
 {\sum_g M_{cg}\cos(\phi_g)} ,
\end{equation}
where $T=8$, $C=104$, $w_c$ is the weight of channel $c$, $\phi_g$ is the latitude at grid point $g$, and $M_{cg}$ is 1 at valid grid points and 0 elsewhere. The masks apply, for example, to sea-surface temperature and sea ice over ocean and soil water over land.

Even after normalization, fields contribute differently to the loss. We choose channel weights empirically to reduce this imbalance and emphasize tropospheric accuracy, increasing the relative contribution of temperature and geopotential compared to vertical velocity, upper-level fields and cloud fields. Appendix~\ref{app:training-config} gives the development rationale, tradeoff and exact weights.

We use NorMuon \citep{li2025normuon}, a variant of the Muon optimizer, for most two-dimensional weights in the transformer blocks and AdamW \citep{loshchilov2019adamw} for the remaining parameters. Muon was introduced in the NanoGPT speedrun \citep{jordan2024muon} and has since been shown to improve convergence in AI weather forecasting \citep{zhdanov2026mosaic,cachay2026ucast}. We find a similar benefit in HealDA, where the NorMuon recipe improves sample efficiency over training with AdamW alone. Appendix~\ref{app:training-config} gives the full training recipe.

\subsection{Time-parallel execution}\label{sec:time-parallel}
Training on an 8-frame observation sequence multiplies data loading, computation and activation memory relative to a single-frame model. Without activation checkpointing, only one or two frames' training activations fit on a Blackwell GPU, and loading the full observation history on one device would add substantial data-loading overhead. Our factorized space--time formulation lets us distribute this work: spatial attention, observation cross-attention and the feedforward MLP act independently within each frame, while temporal attention acts along the time axis independently at each spatial pixel. In between we can re-shard the data between ranks so that the necessary data is available locally.

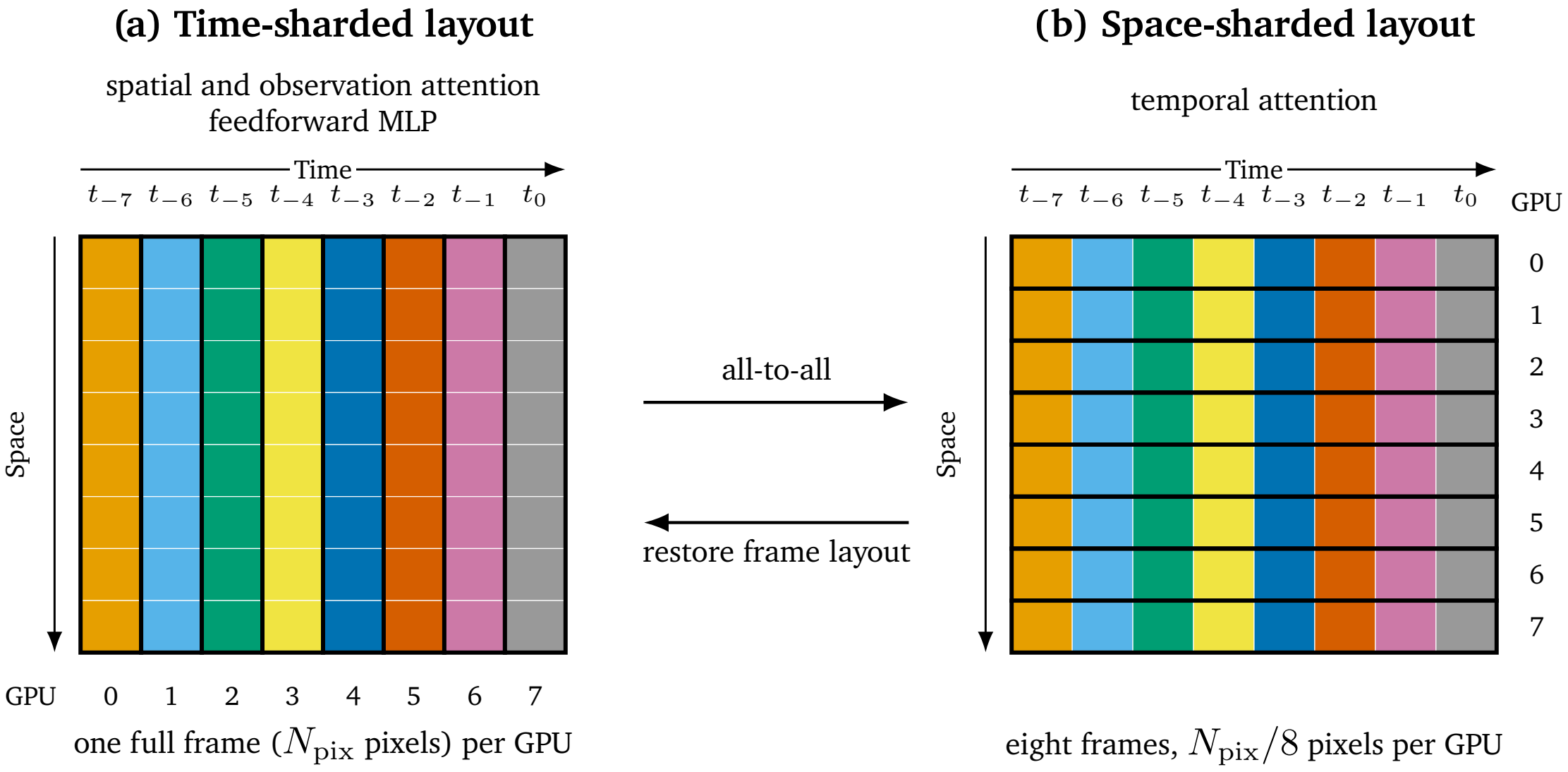
\begin{figure}[H]
\centering
\resizebox{.90\textwidth}{!}{\begin{tikzpicture}[font=\small,>=Latex]
  \definecolor{tp0}{HTML}{E69F00}
  \definecolor{tp1}{HTML}{56B4E9}
  \definecolor{tp2}{HTML}{009E73}
  \definecolor{tp3}{HTML}{F0E442}
  \definecolor{tp4}{HTML}{0072B2}
  \definecolor{tp5}{HTML}{D55E00}
  \definecolor{tp6}{HTML}{CC79A7}
  \definecolor{tp7}{HTML}{999999}

  \def\xl{.75}
  \def\xr{9.35}
  \def\yt{-1.48}
  \def\cw{.56}
  \def\rh{.48}
  \def\gw{4.48}
  \def\gh{3.84}

  \node[font=\bfseries] at (2.99,.46) {(a) Time-sharded layout};
  \node[font=\footnotesize,align=center] at (2.99,-.24)
    {spatial and observation attention\\feedforward MLP};
  \node[font=\bfseries] at (11.59,.46) {(b) Space-sharded layout};
  \node[font=\footnotesize,align=center] at (11.59,-.24)
    {temporal attention};

  \foreach \x/\mid in {\xl/2.99,\xr/11.59}{%
    \draw[->,line width=.55pt] (\x,-.86)--(\x+\gw,-.86);
    \node[font=\scriptsize,fill=white,inner sep=1pt] at (\mid,-.86) {Time};
  }
  \foreach \x/\labelx in {.51/.17,9.11/8.77}{%
    \draw[->,line width=.55pt] (\x,\yt)--(\x,\yt-\gh);
    \node[font=\scriptsize,rotate=90] at (\labelx,-3.40) {Space};
  }

  \node[anchor=east,font=\scriptsize] at (.65,-5.72) {GPU};
  \node[font=\scriptsize] at (14.20,-1.16) {GPU};

  \foreach \c in {0,...,7}{%
    \pgfmathsetmacro{\lx}{\xl+\cw*\c}%
    \pgfmathsetmacro{\rx}{\xr+\cw*\c}%
    \pgfmathtruncatemacro{\frameindex}{\c-7}%
    \node[font=\scriptsize,anchor=base] at (\lx+.28,-1.16) {$t_{\frameindex}$};
    \node[font=\scriptsize,anchor=base] at (\rx+.28,-1.16) {$t_{\frameindex}$};
    \node[font=\scriptsize] at (\lx+.28,-5.72) {\c};
    \foreach \r in {0,...,7}{%
      \pgfmathsetmacro{\yy}{\yt-\rh*\r}%
      \filldraw[fill=tp\c,draw=white,line width=.22pt]
        (\lx,\yy) rectangle ++(\cw,-\rh);
      \filldraw[fill=tp\c,draw=white,line width=.22pt]
        (\rx,\yy) rectangle ++(\cw,-\rh);
    }%
    \draw[black,line width=1.1pt]
      (\lx,\yt) rectangle ++(\cw,-\gh);
  }
  \foreach \r in {0,...,7}{%
    \pgfmathsetmacro{\yy}{\yt-\rh*\r}%
    \draw[black,line width=1.1pt]
      (\xr,\yy) rectangle ++(\gw,-\rh);
    \node[font=\scriptsize] at (14.20,\yy-.24) {\r};
  }

  \draw[->,line width=.8pt] (5.95,-3.01)--(8.40,-3.01);
  \node[font=\footnotesize,fill=white,inner sep=1.5pt]
    at (7.18,-2.70) {all-to-all};
  \draw[<-,line width=.8pt] (5.95,-4.12)--(8.40,-4.12);
  \node[font=\footnotesize,fill=white,inner sep=1.5pt]
    at (7.18,-4.41) {restore frame layout};

  \node[font=\footnotesize] at (2.99,-6.18)
    {one full frame ({\normalsize$N_{\mathrm{pix}}$} pixels) per GPU};
  \node[font=\footnotesize] at (11.59,-6.18)
    {eight frames, {\normalsize$N_{\mathrm{pix}}/8$} pixels per GPU};
\end{tikzpicture}}
\caption{Time-parallel layout of one eight-frame training example. Columns show frames and rows show spatial shards. Colors identify frames, while black outlines mark the latents held by each GPU (GPU 0--GPU 7). (a) Spatial and observation attention and the feedforward MLP use the time-sharded layout. (b) Temporal attention uses the space-sharded layout. The second all-to-all exchange returns each GPU to one complete frame before the MLP.}
\label{fig:time-parallel}
\end{figure}

In the time-sharded layout shown in Figure~\hyperref[fig:time-parallel]{\ref*{fig:time-parallel}a}, each of $N$ GPUs owns $T/N$ frames, loads their observations and ERA5 targets, and computes their spatial and observation attention. Temporal attention needs all frames at a location, so an all-to-all exchange redistributes the latents into spatial shards: Each GPU holds all $T$ frames for $N_{\mathrm{pix}}/N$ pixels and computes temporal attention batchwise across those pixels (Figure~\hyperref[fig:time-parallel]{\ref*{fig:time-parallel}b}). A second exchange restores the time-sharded layout before the feedforward MLP. These exchanges change ownership of the latent tensor while preserving the space--time operations described above.
In practice, we find this parallelism strategy gives a small performance gain over using context-parallelism \citep{Yang2024ContextPF} in the spatial attention operation and can be implemented in just a few lines of code.

Observation tokenization, patch embedding and final decoding also operate on each GPU's assigned frames. Parallel work therefore extends through the model, with two all-to-all exchanges per transformer block. In our training setup, $T=N=8$: each GPU processes one complete frame in the time-sharded layout and all eight frames for 6,144 pixels in the space-sharded layout. Four such groups process independent samples through data parallelism.

\subsection{Compute and memory requirements}
We train HealDA v2 for about 1.16 million 8-frame samples on 32 NVIDIA GB300 GPUs, using eight-way time parallelism and four-way data parallelism (Table~\ref{tab:training}).

Inference through Earth2Studio takes $\sim$20 seconds per global analysis on an NVIDIA H100 GPU, excluding data download time. CPU-side BUFR decoding and observation loading account for $\sim$15 seconds of this runtime. Offline preprocessing and model-parallel inference can reduce inference time. For example, using our training-optimized Parquet format, inference takes $\sim$0.9 seconds per analysis on four GB300 GPUs.

\subsection{Verification methods}\label{sec:verification}
We assess HealDA v2's AI-generated analysis both through its error relative to ERA5 and by the skill of the forecasts it initializes. In each forecast comparison, the model and initialization times are held fixed while the initial state changes among HealDA v2, ERA5, and IFS control-fc0. We run forecasts through Earth2Studio \citep{earth2studioCode} and use its online scoring to accumulate scores as forecasts are generated, avoiding storage of full ensemble forecast trajectories. Our evaluation period spans 1 January 2025 through 23 November 2026.

By considering both gridded (ERA5) and observation verification, we obtain a fuller view of the model performance.

Our primary forecast comparisons use 06/18 UTC initializations, when HealDA v2 and ERA5 both use observations up to 3 hours after the analysis time (Section~\ref{sec:analysis-timing}). While comparisons at 00/12 UTC are confounded due to ERA5's additional 6-hour obs lookahead at those states, we nonetheless report the 00/12 UTC comparisons separately in Appendix~\ref{app:verification-0012}.

For forecast comparisons, we estimate 95\% confidence intervals from 1,000 paired bootstrap resamples of initialization times; dots on the scorecard denote statistically significant findings. Appendix~\ref{app:verification-detail} gives the scoring definitions and experiment details.

\subsubsection{Verification against gridded analyses}
For all gridded comparisons, we use ERA5 as the common verifying analysis. We compute global RMSE on the $0.25^\circ$ grid using cosine-latitude area weights. Only the specific-humidity profile in Figure~\hyperref[fig:analysis-levels]{\ref*{fig:analysis-levels}e} excludes cells below the ERA5 surface, using the same surface-pressure criterion for each system. All other gridded humidity scores use the full grid.

The ensemble forecast experiments  use 16 members of FCN3, Aurora 1.5 ENS and WeatherNext 2, integrated for 10 days in 6-hour steps. We randomly select 64 initialization times per year in each UTC group, 06/18 and 00/12, and retain initialization times covered by the verification period. This gives 119 initialization times in each UTC group.
We verify forecasts against ERA5, using ERA5T \citep{ecmwfEra5Documentation} where final ERA5 was unavailable when scores were computed. Ensemble forecast skill is measured with the fair continuous ranked probability score (CRPS) \citep{gneiting2007scoring,ferro2014fair}. We summarize forecast skill through the forecast lead at which Z500 CRPS first exceeds $100\,\mathrm{m^2\,s^{-2}}$, linearly interpolating between the 6-hour leads that bracket the crossing.

\subsubsection{Verification against observations}
We also verify forecasts against radiosonde and surface-station measurements, which provide a reference independent of HealDA's ERA5 training targets. At short leads, verification against ERA5 can favor forecasts initialized from analyses that closely resemble ERA5. The observation comparison helps reveal whether improvements verified against ERA5 also hold against in-situ measurements.

For the observation verification comparisons, we use deterministic Aurora 1.5 forecasts and report RMSE. We sample a larger 256 initialization times per year in each UTC group and retain those for which all initial states and the full 10-day verification period are available. This gives 477 initializations at 06/18 UTC and 485 at 00/12 UTC.

Verification uses radiosonde and surface station observations from NNJA-AI \citep{nnjaAiData}, with forecasts bilinearly interpolated to report locations and every initial-state source scored on the same reports. Radiosonde coverage is concentrated at 00/12 UTC, so we verify upper-air forecasts only at those valid times. Surface observations are scored at every 6-hour lead. To account for terrain differences, we adjust t2m forecasts to station elevation using a fixed lapse rate of $6.5\,\mathrm{K\,km^{-1}}$ and retain stations within 250 m of the ERA5 terrain, following ECMWF verification practice \citep{ecmwf2024t2mVerification}. Appendix~\ref{app:obs-protocol} gives the matching windows and elevation correction.

To remove gross errors remaining in the archive, we screen reports against ERA5 and IFS control-fc0 at the verification valid time, using the same report-matching windows as for the forecasts. A report is rejected only when its departure exceeds a field-specific limit against both references. We apply the same screening decisions to all forecast leads and initial-state sources. We use WMO-No.~485 limits for geopotential height, temperature and vector wind \citep{wmo2023manual}. WMO provides no specific-humidity limits, so we choose humidity thresholds at a comparable multiple of the observation-minus-ERA5 departure spread (Appendix~\ref{app:obs-protocol}).

At each lead, observation RMSE is the square root of the mean squared error over all retained forecast--report pairs across initialization times. Each pair receives equal weight, so initialization times with more reports contribute more to the pooled score. Vector-wind error combines the squared errors of both components. Relative changes use ERA5 initialization as the baseline, with negative values indicating lower RMSE. Appendix~\ref{app:obs-protocol} gives the observation-specific uncertainty and significance tests. Humidity levels above 200 hPa are hatched because radiosonde humidity measurements have significant noise at these levels. Lead-zero values measure fits to assimilated observations and are excluded from independent forecast-skill claims.

\section{Results}\label{sec:results}
\subsection{Analysis quality}\label{sec:analysis-results}

\begin{figure}[!t]
\centering
\includegraphics[width=.90\textwidth]{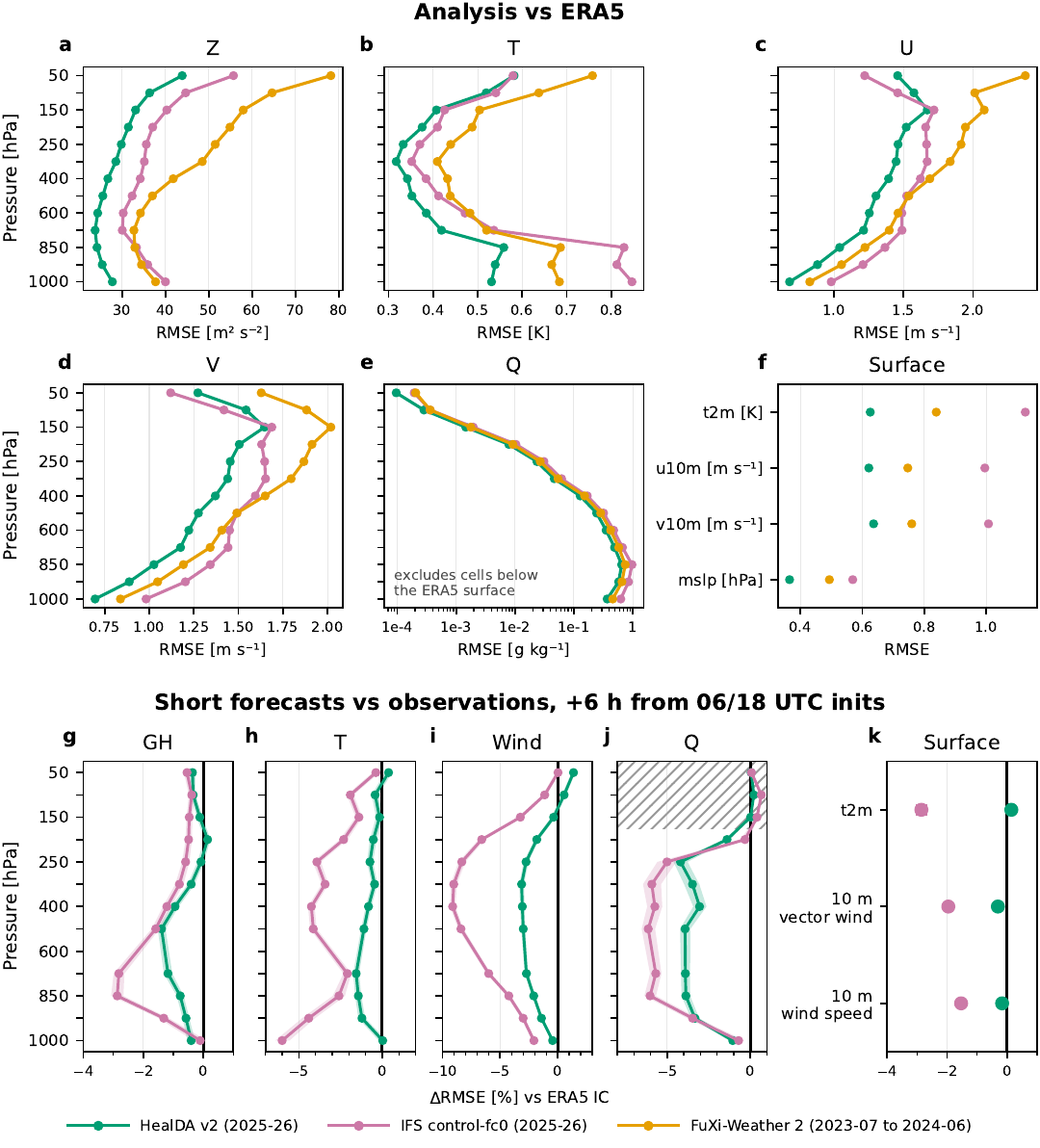}
\caption{Analysis agreement and short-forecast verification. (a--f) Global RMSE against ERA5 on the $0.25^\circ$ grid. HealDA v2 and IFS control-fc0 use the common 2025--2026 period; FuXiWeather2 uses July 2023 through June 2024. Only the specific-humidity profile in (e) masks cells where pressure is greater than or equal to ERA5 surface pressure, applying the same mask to all systems. (g--k) Percentage RMSE differences from ERA5 initialization for 6-hour deterministic Aurora 1.5 forecasts initialized at 06/18 UTC and verified against radiosondes and surface stations. GH denotes geopotential height, and Wind denotes vector wind. Bands and bars show 95\% paired bootstrap intervals. Hatching marks levels above 200 hPa, where radiosonde humidity measurement noise is significant.}
\label{fig:analysis-levels}
\end{figure}

We first assess analysis quality through agreement with ERA5, comparing HealDA v2 with the latest operational IFS initial conditions, IFS control-fc0 (Figure~\hyperref[fig:analysis-levels]{\ref*{fig:analysis-levels}a--f}). As a point of reference from another $0.25^\circ$ AI data assimilation system, we include FuXiWeather2, scoring the full year of analyses they released \citep{xu2026fuxiweather2}. ERA5 is HealDA v2's training target and was produced with an earlier IFS cycle, so agreement with it can partly reflect shared biases. We therefore use in situ observations as an independent check on analysis quality, verifying short forecasts initialized from HealDA v2, ERA5, and IFS control-fc0 (Figure~\hyperref[fig:analysis-levels]{\ref*{fig:analysis-levels}g--k}).

Overall, the evolution from HealDA v1 to v2 has dramatically reduced analysis error relative to ERA5, with Z500 RMSE falling from 49 to $26\,\mathrm{m^2\,s^{-2}}$ in their respective evaluation periods (Table~\ref{tab:v1-v2}).
This analysis quality is competitive with strong baselines. HealDA v2 agrees more closely with ERA5 than IFS control-fc0 does for all surface fields shown and at pressure levels from 1000 to 150 hPa. IFS control-fc0 agrees more closely for some stratospheric wind and temperature fields. HealDA v2 also agrees more closely with ERA5 than FuXiWeather2 does across all fields. While differences in observation inputs, training periods, and assimilation windows preclude a like-for-like comparison, a full year of evaluation against ERA5 at the same $0.25^\circ$ resolution provides a broad indication of relative analysis quality.

To further assess analysis quality, we apply the observation verification protocol in Section~\ref{sec:verification} to 6-hour forecasts initialized at 06/18 UTC. These forecasts verify at 00/12 UTC, when radiosonde coverage is denser. The verifying observations fall outside the assimilation windows of HealDA v2, ERA5, and IFS control-fc0 and can therefore be treated as independent of those assimilation steps.\footnote{While we can use cross-validation on held-out observations for HealDA, this is not practical for the other baselines.} At this short lead, there is little time for forecast errors to grow, so differences in errors against observations primarily reflect the quality of the analyses used to initialize the same forecast model.

HealDA v2 initialization generally improves on ERA5 initialization, with the largest gains in the troposphere (Figure~\hyperref[fig:analysis-levels]{\ref*{fig:analysis-levels}g--k}). Stratospheric wind errors are slightly higher at some levels, echoing HealDA v2's weaker agreement with ERA5 than IFS control-fc0 at those levels. That HealDA v2 improves these forecasts could be viewed as surprising, given that the model was trained on ERA5; see concluding discussion for associated speculation.

IFS control-fc0 appears to be the highest quality analysis in this comparison. Despite its expected larger differences from ERA5, it generally yields the lowest short-forecast errors against observations, indicating higher analysis quality---a finding that will be reinforced by the longer-lead forecast comparisons below.

Spatial maps confirm close visual agreement of HealDA v2 analyses with ERA5 (Appendix~\ref{app:spatial}), while the power spectra reveal reduced power at the smallest scales (Appendix~\ref{app:spectra}), consistent with the smoothing expected from a deterministic regression-trained model. This smoothing can favor HealDA v2 in RMSE comparisons with the sharper IFS control-fc0 fields, which retain more small-scale power after regridding from their native $\sim$9 km grid, particularly for specific humidity, temperature, and wind. Because geopotential is spatially smoother, its RMSE is less affected by differences in small-scale power. The nearly halved Z500 RMSE thus provides particularly clear evidence of improved analysis accuracy. As we will see below, these smoother analyses still initialize skillful forecasts with data-driven models.

\subsection{Forecast skill}\label{sec:forecast-results}

The most important test of analysis quality is the skill of the forecasts it initializes.
For context, HealDA v1 suggested that using AI instead of standard initialization approaches led to a systematic skill deterioration equivalent to losing 12--24 hours of lead time.

\begin{figure}
\centering
\includegraphics[width=.88\textwidth]{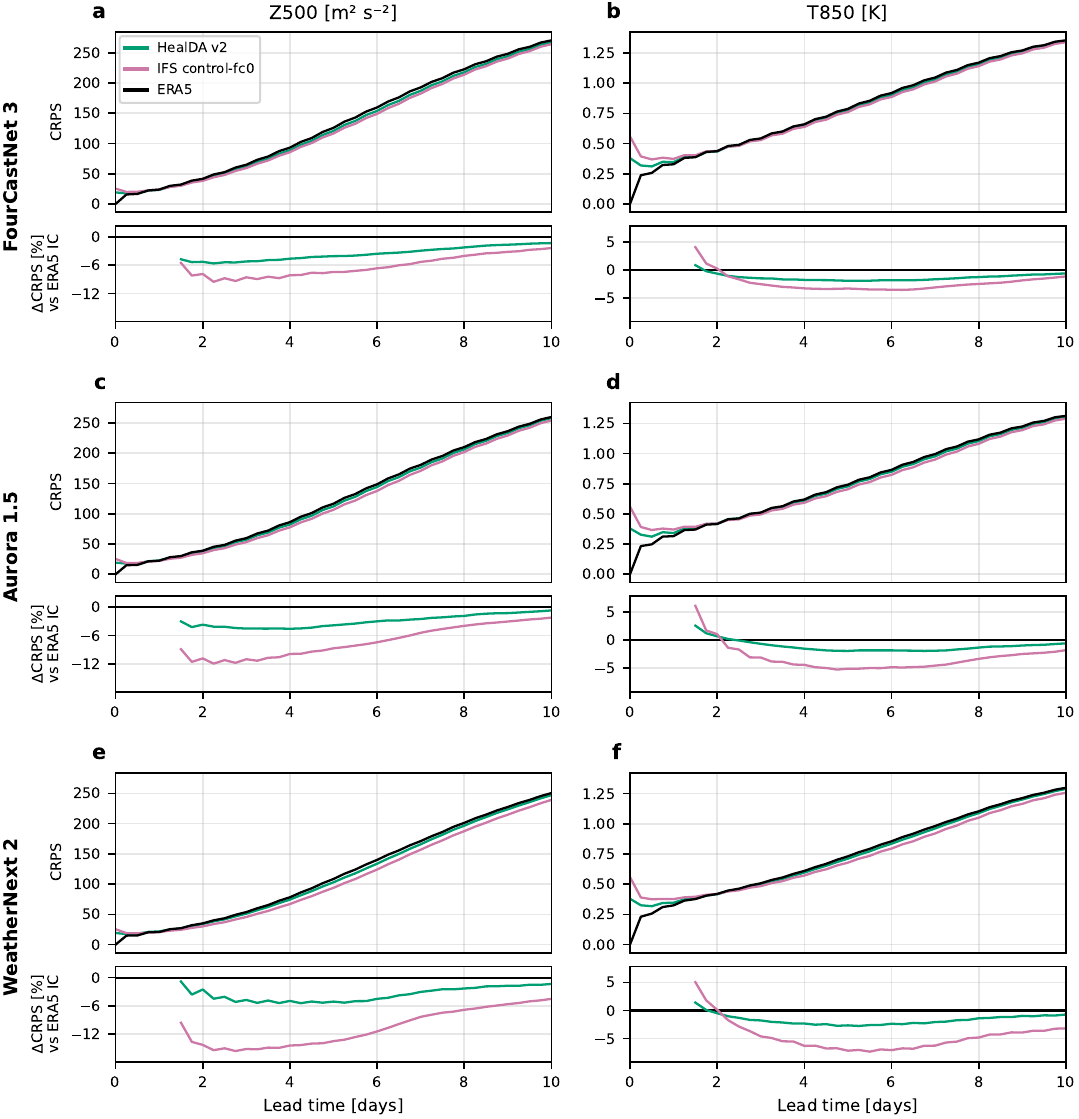}
\caption{Ensemble CRPS against ERA5 for Z500 and T850, using 16-member, 10-day forecasts initialized at 06/18 UTC during the evaluation period. Lower subpanels show percentage CRPS differences from ERA5 initialization from 36 hours onward; negative values indicate lower CRPS.}
\label{fig:upper-curves}
\end{figure}

\begin{figure}
\centering
\includegraphics[width=.88\textwidth]{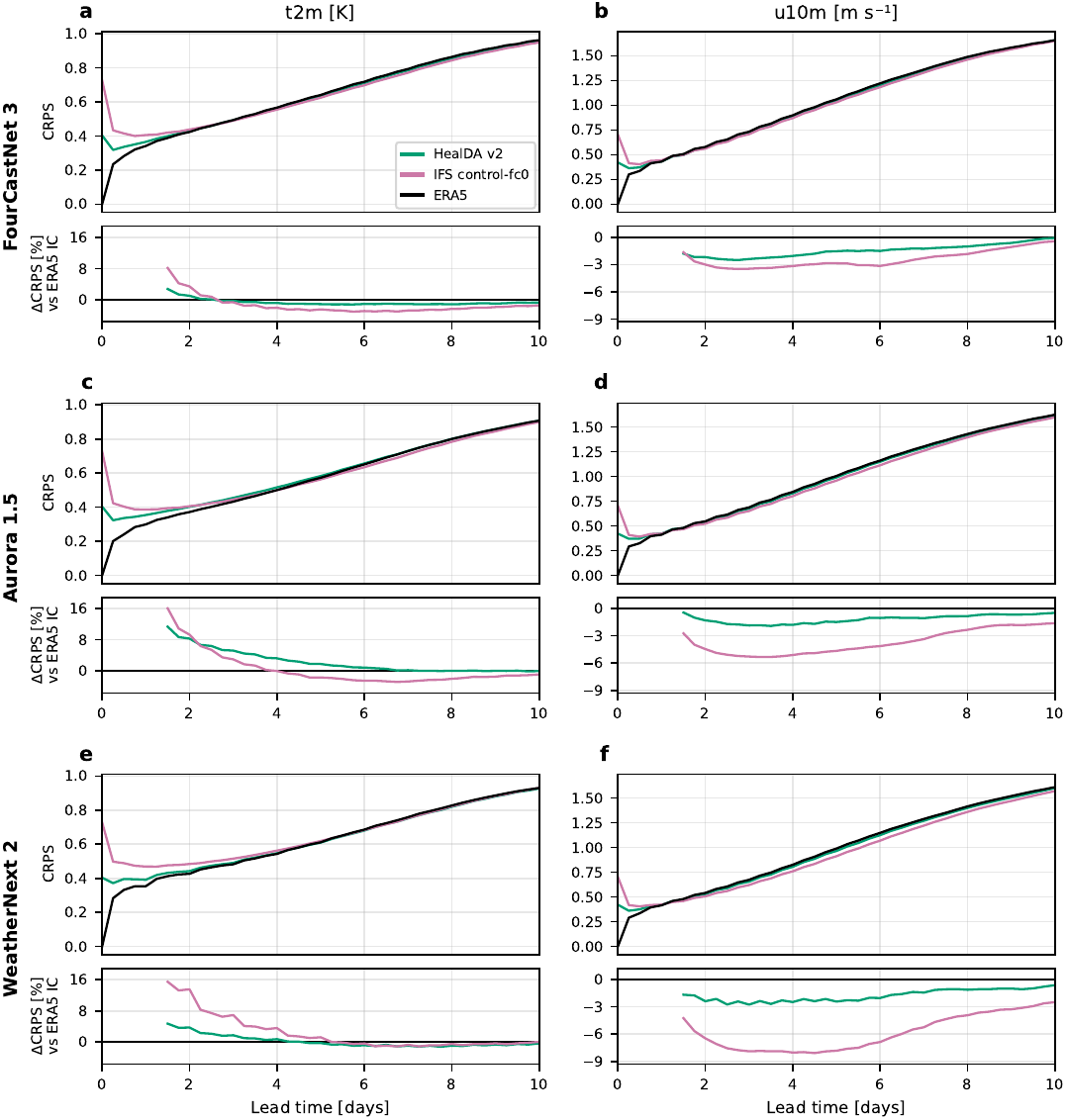}
\caption{Ensemble CRPS against ERA5 for t2m and 10 m zonal wind, using 16-member, 10-day forecasts initialized at 06/18 UTC during the evaluation period. Lower subpanels show percentage CRPS differences from ERA5 initialization from 36 hours onward; negative values indicate lower CRPS.}
\label{fig:surface-curves}
\end{figure}

Our updated major finding is that \textit{HealDA v2 now leads to forecasts that outperform those initialized by ERA5}. That is, at 06/18 UTC, when both analyses have the same observation lookahead, HealDA v2 exceeds ERA5-initialized medium-range ensemble skill across FCN3, Aurora 1.5 ENS and WeatherNext 2 (green vs. black lines in Figures \ref{fig:upper-curves} and \ref{fig:surface-curves}); validation against observations instead of ERA5 leads to a similar conclusion (Appendix \ref{app:forecast-vs-obs}).
This progress comes from improving the standalone analysis, without retraining the forecast models. Thus it represents a milestone for the use of AI in the state estimation component of the forecasting pipeline.

\begin{figure}[!t]
\centering
\includegraphics[width=\textwidth]{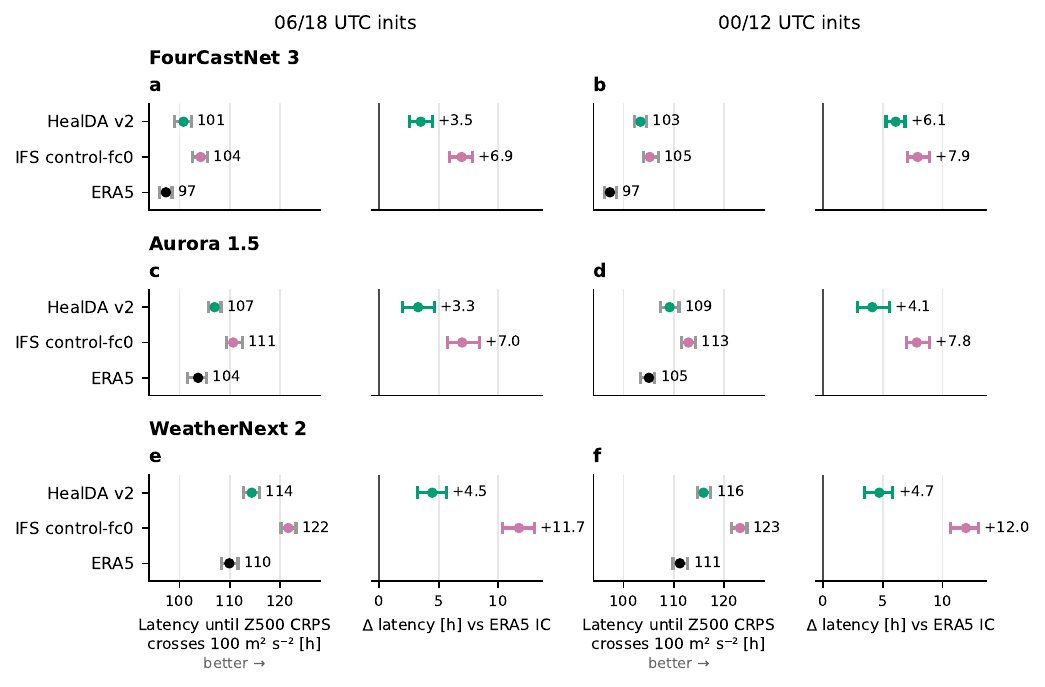}
\caption{Latency until mean Z500 CRPS against ERA5 first exceeds $100\,\mathrm{m^2\,s^{-2}}$, measured from the end of the observation window. The window ends 3 hours after initialization for HealDA v2, 3 hours for IFS control-fc0, and 3 or 9 hours for ERA5 at 06/18 or 00/12 UTC, respectively. The right panels show differences from ERA5 initialization. Positive differences mean the forecast stays below the error threshold for longer. Whiskers show 95\% bootstrap intervals for crossing times on the left and 95\% paired bootstrap intervals for differences on the right.}
\label{fig:crossing}
\end{figure}

The clearest demonstration of the associated forecast skill gain is seen in probabilistic skill for tropospheric fields (Figure~\ref{fig:upper-curves}).
The Z500 and T850 CRPS curves show that at longer lead times, where analysis will be less sensitive to the choice of verification data, forecasts initialized from HealDA outperform forecasts initialized from ERA5, across three different forecast models. The full scorecards for WeatherNext 2 and Aurora 1.5 ENS show that these gains extend to most fields at longer leads (Figure~\ref{fig:crps-scorecards}). As summarized in Figure~\ref{fig:crossing}, the gain in Z500 forecast skill at 06/18 UTC corresponds to more than 3 hours of lead time, for each of the three models, as measured by when mean CRPS first exceeds $100\,\mathrm{m^2\,s^{-2}}$.

 HealDA v2 states are not the best available analysis for initializing AI forecasts in our comparison. IFS control-fc0 initialization improves medium-range forecast skill relative to ERA5 and HealDA v2 initialization (Figure~\ref{fig:upper-curves}). Its advantage over ERA5-initialization amounts to 7--12 hours of lead time on the Z500 threshold metric (Figure~\ref{fig:crossing}). Interestingly, this benefit extends to FCN3, even though it was trained only on ERA5 \citep{bonev2025fcn3}; unlike Aurora 1.5 ENS and WeatherNext 2, FCN3 was not fine-tuned on HRES \citep{weyn2026aurora15,alet2025fgn}. The fact that FCN3 performs better with IFS control-fc0 even though it was not trained on it provides further evidence that IFS control-fc0 is simply a better estimate of the unknown ground truth. While fine-tuning methods like HealDA v2 should allow AI state estimation models to capture similar skill gains, this finding supports our core premise that the initialization problem can be meaningfully decoupled from forecast.

The dependence of forecast accuracy on the time of day of the initial condition is also worth noting in Figure \ref{fig:crossing}. In particular, 00/12 UTC initial times result in more accurate forecasts across the board, likely because more conventional observations are available at that time. But the impact is much larger for ERA5 (6--7 hours) than for the other analyses (1--2 hours). The most likely explanation is that ERA5's 12-hour assimilation window gives its 00/12 UTC analyses 9 hours of observation lookahead, 6 hours more than HealDA v2 and the operational IFS initial conditions use (Section~\ref{sec:analysis-timing}).

At 00/12 UTC, ERA5's observation window extends 6 hours later than HealDA v2's, yet ERA5 gains at most 2 hours of nominal forecast lead time. If each forecast could be issued as soon as its observation window closed, HealDA v2 would therefore give users 4--6 more hours of lead time at the same forecast skill (Figure~\hyperref[fig:crossing]{\ref*{fig:crossing}b,d,f}). For this reason, we emphasize that ERA5 at 00/12 UTC cannot be considered \emph{better} than HealDA when initializing forecasts in real time. We revisit this latency tradeoff in Section~\ref{sec:hourly}, where we test whether extending HealDA v2's observation cutoff improves forecast skill enough to justify the extra wait.

It is also encouraging that HealDA shows a gain in skill similar to that of the operational IFS at these initialization times, suggesting that it is responding reasonably to the improved observations available then. See Sec. \ref{sec:denial} for a more comprehensive view on the sensitivity to observation inputs.

\subsection{Sensitivity to observation inputs}\label{sec:denial}

It is natural to wonder which observation families HealDA v2 relies on. We test this with observation-denial experiments, analogous to those used in NWP DA \citep[Section~2.1]{healy2024observingSystem}. This is readily tested at inference by withholding one observation family at a time and comparing the resulting forecasts with those initialized from a control analysis that assimilates all available observations. We note this does not require retraining of HealDA; the trained model can be used flexibly at inference time with any set of observations withheld. With AI models for both assimilation and forecasting, such denial experiments are cost efficient.

\begin{figure}
\centering
\includegraphics[width=.85\textwidth]{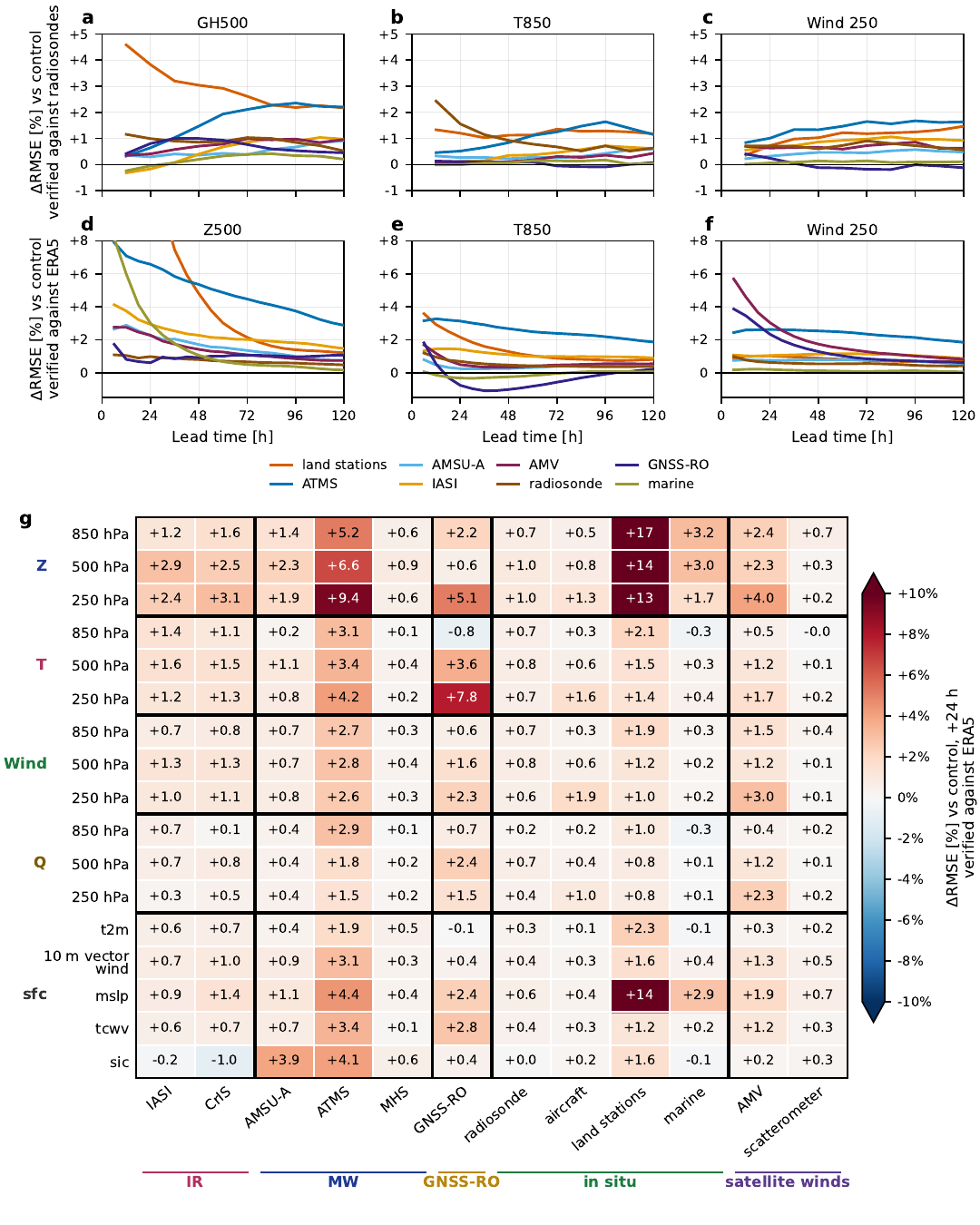}
\caption{Forecast response to withholding individual observation families from HealDA v2 at inference. Changes are relative to a control retaining all families. (a--c) RMSE against radiosondes for 00/12 UTC initializations. (d--f) RMSE against ERA5, pooling both UTC groups. Curves show selected observation families; (g) includes all twelve families at 24 hours. Land-station and marine penalties exceed the displayed range at some early leads. Cells whose 95\% paired bootstrap intervals include zero are shown with lighter shading.}
\label{fig:obs-denial}
\end{figure}

We use the same initialization sample as in Section~\ref{sec:verification}. Figure~\ref{fig:obs-denial} shows how forecast errors change when each family is withheld. The denial responses broadly match the physical information supplied by each observation family. Withholding land-station reports, which include station pressure measurements, has the largest effects on mean sea-level pressure and geopotential fields, consistent with the hydrostatic relationships that link station pressure to both sea-level pressure and geopotential aloft. Withholding ATMS produces some of the largest forecast error increases through day 5, consistent with microwave sounders being a core component of the global observing system for NWP \citep{bormann2019globalOSE}.

\begin{samepage}
\subsection{Hourly data assimilation}\label{sec:hourly}

The low computational cost of AI data assimilation and forecasting makes it possible to update forecasts as observations arrive. The practical question is whether launching a new forecast improves on continuing the previous one. We test HealDA v2's ability to provide new initial conditions in this setting by progressively extending the observation cutoff in its final frame while keeping the earlier frames and model weights fixed.

\end{samepage}

We update the analysis at 06/18 UTC and compare the resulting forecasts with those initialized six hours earlier, at 00/12 UTC, from full-window HealDA v2 analyses. For an update at $t_0$, the final observation frame starts at $t_0-3$ h, where the previous cycle's observation window ends. We test cutoffs of $-1$, $0$, $+1$, $+2$, and $+3$ h relative to $t_0$. In this retrospective experiment, we apply each cutoff to measurement times in the NNJA archive, so the analysis may include reports that would not yet have arrived in real time. Each analysis initializes a 16-member Aurora 1.5 ENS forecast. We score the forecasts at common valid times, so the previous forecast is evaluated six hours further along.

\begin{figure}[!t]
\centering
\includegraphics[width=\textwidth]{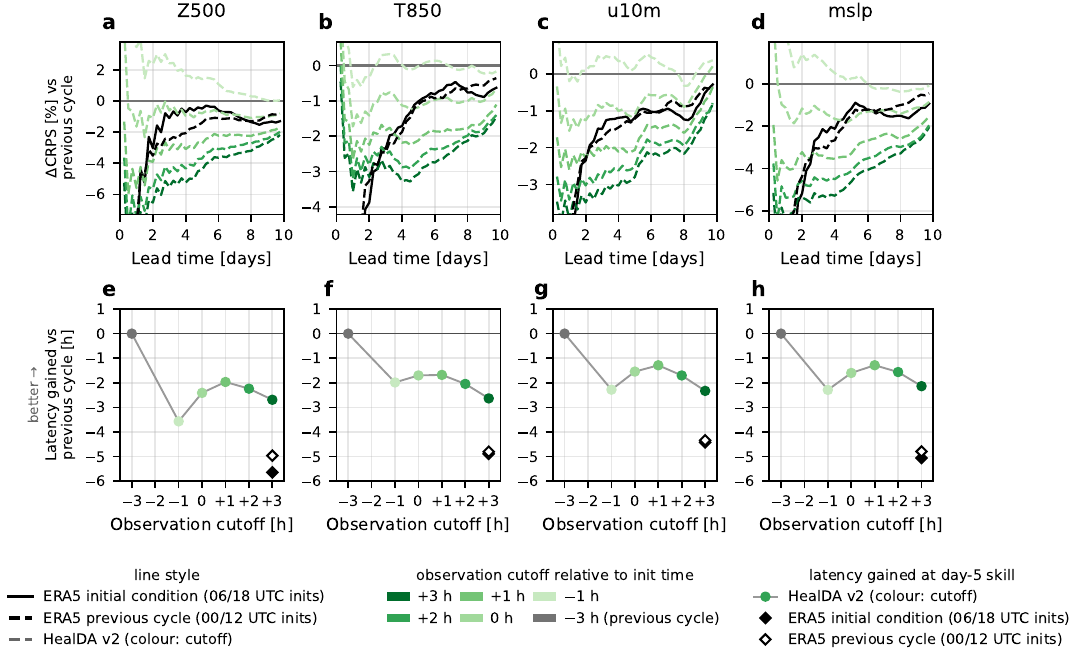}
\caption{Sensitivity of Aurora 1.5 ensemble forecasts to the observation cutoff in HealDA v2's final frame. (a--d) Percentage change in CRPS verified against ERA5 relative to the previous-cycle HealDA v2 forecast, evaluated at common valid times. Negative values indicate lower error. (e--h) Latency gained relative to that same forecast at its day-5 CRPS. Positive values indicate that the gain in forecast skill exceeds the extra time spent waiting for observations. Both ERA5 diamonds are plotted at $+3$ hours because their observation windows end at the same time.}
\label{fig:hourly-cutoff}
\end{figure}

The upper panels of Figure~\ref{fig:hourly-cutoff} show changes in CRPS relative to the forecast initialized from the previous-cycle HealDA analysis. With only 2 hours of observations in the final frame (cutoff $-1$ h), the new forecasts generally score worse. But by 3 hours (cutoff $0$ h), forecast errors decrease, and each additional hour of observations brings further gains.

The lower panels show whether those gains offset the wait for observations. Using the definition of latency in Section~\ref{sec:analysis-timing}, we measure the time from each forecast's observation cutoff to the valid time at which it reaches the previous-cycle HealDA forecast's day-5 CRPS. The $+1$ h cutoff comes closest to breaking even, but none of the tested updates does so at day-5 skill. The full-window update improves forecast skill, but the gain falls about 2--3 hours short of the extra wait. This shortfall is comparable to the roughly 2-hour skill advantage of HealDA at 00/12 UTC initializations over 06/18 UTC initializations shown in the primary forecast comparison (Figure~\ref{fig:crossing}). Differences in ensemble spread may also affect the CRPS comparison because the previous forecast is one step further along at the same valid time.

In contrast, for ERA5, forecasts initialized from successive analyses have nearly overlapping CRPS curves and similar latency at day-5 skill (Figure~\hyperref[fig:hourly-cutoff]{\ref*{fig:hourly-cutoff}a--d} and \hyperref[fig:hourly-cutoff]{e--h}, respectively). This is expected because the two initial states lie on the same 4D-Var trajectory and share an observation cutoff (Section~\ref{sec:analysis-timing}). HealDA v2 encodes observations as a variable-size set, so it can produce a fresh analysis using the measurements available so far, hourly or at finer intervals as observations arrive.

\begin{samepage}
\section{Discussion}

The second version of our data assimilation model improves accuracy and can initialize several state-of-the-art AI forecast models in real time.
Architecture improvements include an attention-based encoder that enables more efficient cross-sensor learning, a video architecture capable of processing observations in parallel across multiple GPUs, and native support for 0.25-degree outputs.
To enable real-time use, we switched to the NNJA observation dataset \citep{Frolov2026} and now estimate additional channels needed by downstream forecast models.

\end{samepage}

HealDA v2 shows that a standalone observation-to-state model can provide initial conditions with medium-range forecast skill exceeding that of ERA5 initialization when the observation lookahead is the same. This result extends across independently trained AI forecast models, with verification against ERA5 and independent radiosondes and surface stations. Improving the analysis alone extends FCN3's skillful forecast lead by about 16 hours on the Z500 threshold metric. Broader field coverage and native $0.25^\circ$ output enable WeatherNext 2, adding a further $\sim$13 hours on the same metric (Table~\ref{tab:v1-v2}). Together, these advances in analysis quality and forecast-model compatibility yield $\sim$29 hours of additional forecast lead relative to v1---more than 1 day gained in less than a year. For context, medium-range NWP forecast skill has historically improved by about 1 day per decade \citep{bauer2015quiet}.

Our finding that HealDA systematically outperforms ERA5 when initializing forecasts is surprising and requires explanation. How can a model outperform its own training data?
We speculate two possible explanations for this. First, because of its deterministic loss, HealDA acts as a filter removing target variance unexplained by the input observations. This filtering property may be beneficial when initializing AI forecasts. Second, ERA5 is itself a non-stationary dataset whose accuracy varies in time with changes in the assimilated observations. For example, radiosonde measurements are concentrated at 0 and 12 UTC. ERA5's fixed 12-hour data assimilation window also means that states closer to the beginning of the window see observations from further in the future (Figure~\hyperref[fig:observation-timing]{\ref*{fig:observation-timing}b}).
There is evidence that HealDA is learning from these more accurate, longer-lookahead 00/12 UTC states in ERA5. At 06/18 UTC, when both systems have equal lookahead, HealDA initialization improves forecast skill (Figure~\hyperref[fig:crossing]{\ref*{fig:crossing}a,c,e}). At 00/12 UTC, when ERA5 has 6 hours of additional lookahead over HealDA, ERA5 yields more skillful forecasts at the same lead time (Figure~\ref{fig:forecast-relative-0012}), although HealDA retains its advantage in terms of latency (Figure~\hyperref[fig:crossing]{\ref*{fig:crossing}b,d,f}).

We have carried over the core philosophy of HealDA v1 that the initialization can be developed independently from any particular forecast model and used with all of them.
This makes the model easier to use across the ecosystem of available models, and, critically for us, it is easier to develop a system with fewer interacting components and tuning choices than an end-to-end assimilation--forecast system.
While practical, this decision does involve tradeoffs versus the more monolithic approach of developing an end-to-end forecast: it increases the reliance on a high-quality physics reanalysis that is only infrequently updated; it requires closely tracking various downstream forecast models which, for better or worse, always seem to be adding new inputs in each version; it reduces the opportunities for development synergies where forecast improvements translate to higher-quality state estimates.

Another core premise behind our choice of target data is that some physical prior is needed to blend imperfect observations into a dense state estimate. This is a practical launching pad, since it allows building on decades of progress in NWP, but recent work in observation-based supervision has emerged to challenge this assumption. Training against observations could provide a further constraint beyond emulating that target, as explored in FuXiWeather2 \citep{xu2026fuxiweather2}.
AIFS-DOP \citep{pinnington2026aifsdop}, StormScope \citep{pathak2026stormscope}, and WeatherDreamer \citep{ZeusAIModel} go further by learning observation-to-observation forecasts without gridded analysis targets, demonstrating an alternative to inheriting the information limits of a supervisory analysis.
While these efforts are promising, it is fair to say their application to synoptic-scale atmospheric prediction is immature compared to other areas of Earth observation where the dynamics of the underlying system are less cleanly described by known physical equations \citep{OlmoEarth,AlphaEarth}.
Nevertheless, the architecture introduced here solves many of the same challenges around scaling to numerous and heterogeneous input observations so may benefit these efforts.

Even if physics-based DA is required for training a model like HealDA, the computational speedup creates new opportunities. Since fast and accurate emulators of both the DA system and forecast component are now available, we hope that physics-based data assimilation can be freed from the burden of real-time latency requirements that limit the quality of the analyses they produce. Forecasting centers could produce training datasets optimized for analysis quality on a trailing basis, using longer assimilation windows, better quality control, and more optimization steps without operational latency constraints. An AI emulator could then be deployed in real time. Cost-efficient AI emulators can also be used for quickly testing the impact of changes to observations (see e.g. Section \ref{sec:denial}) or to provide state estimates at lower latency than the 6-hourly cycle commonly used.

While we have not demonstrated careful ablations on the architecture, we can offer some more informal lessons on the changes that mattered. Changing to the video transformer allowed splitting the observation window into multiple frames, which allowed scaling the compute of the model, the length of the observation window, as well as the overall number of observations that could be used without exceeding available memory. In the course of development, we consistently saw improvements from scaling these dimensions, and the longer window is  especially important for HealDA since it does not use a background field to encode information from prior observations.
The cross-attention observation encoder allowed better cross-sensor learning as fewer unique parameters are associated with each individual sensor, which translated empirically to better skill.

Clearly more work remains. HealDA v2 is outperformed in recent years by the operational IFS initial conditions both in terms of skill versus observations and when initializing downstream forecasts. IFS control-fc0 adds 7--12 hours of forecast lead over ERA5 initialization at 06/18 UTC. Thus training on recent operational analyses \citep{ecmwfIFS49r1,ecmwfIFS50r1}, or ERA6 when available \citep{ecmwfEra6Production}, could transfer advances beyond ERA5's frozen assimilation system \citep{hersbach2020era5} to HealDA. Robustness to changing observation availability and quality remains essential for operational use, and in practice we have found some quality control necessary during inference to achieve the best performance.
Our model can lose skill when used to provide an analysis updated on an hourly basis in the first few hours of the latest assimilation window (see Section ~\ref{sec:hourly}).
While we train HealDA v2 on $0.25^\circ$ ERA5 analyses, its predictions are smoother than the training targets, although it is unclear if this matters for forecast accuracy.
Finally, the observing system is always changing, and it is important to investigate the requirements and methodology for training on new satellite data streams.
Together, these developments could make HealDA a more robust and responsive analysis component for operational AI forecasting, providing initial conditions that reflect the latest observations while remaining calibrated to the evolving observing system.

\section*{Code availability}
The HealDA training code is available on GitHub \citep{healdaCode}. The results reported here use the Muon-trained checkpoint \texttt{healda\_v2\_muon.checkpoint}, available on Hugging Face at revision \href{https://huggingface.co/nvidia/healda-v2/commit/e6a7ed5ef168c9d681a46b1e46644884829f923c}{\texttt{e6a7ed5}}. HealDA v2 inference is also available through \href{https://github.com/NVIDIA/earth2studio}{Earth2Studio}.

\section*{Acknowledgments}
We thank Christopher Miller and Nicholas Silverman (MITRE) and Sergey Frolov, Chong-Chi Tong, and Laura Slivinski (NOAA) for their feedback as HealDA evolved from v1 to v2. We thank Ryan Keisler, Daniel Rothenberg, and their colleagues at Brightband for feedback on HealDA v2. We thank Dan Holdaway (NOAA OMD) for helpful discussions. We also thank the Earth2Studio team for building an easy-to-use inference framework that let us run multiple forecast models through a common interface.

\begingroup
\sloppy
\setlength{\bibsep}{0pt}
\bibliographystyle{unsrtnat}
\bibliography{references}
\endgroup

\clearpage
\appendix
\section{Observation inventory and preparation}\label{app:observations}
\subsection{Observation sources and coordinates}
We use the NNJA BUFR archive, available under \texttt{observations/reanalysis/} in the \nolinkurl{s3://noaa-reanalyses-pds} bucket \citep{noaaNnjaObs}.

Table~\ref{tab:obs-inventory} lists the observation streams and the quantities read from each. For each measurement, we use its value, location, time and source identifiers, together with pressure and height for conventional observations or viewing geometry for satellite sounders. Available quality metadata are used for screening. We follow GSI documentation when interpreting the BUFR codes and metadata conventions \citep{dtcGsi2016,noaaGsiCode}.

For conventional PrepBUFR reports, we read the original measurement event and its associated quality mark, excluding later adjusted values and the stored first guess \citep{ncepPrepbufr}. The retained quality marks may still reflect upstream checks against a GDAS forecast. Observation values are z-scored using a mean and standard deviation computed for each channel; for satellite channels, the normalization statistics are averaged across platforms.

\begin{table}[H]
\centering
\caption{HealDA v2 observation inputs. The multi-mission rows list examples.}\label{tab:obs-inventory}
\fontsize{8.5}{10}\selectfont
\setlength{\tabcolsep}{4pt}
\begin{tabular}{@{}>{\raggedright\arraybackslash}p{.19\linewidth}>{\raggedright\arraybackslash}p{.37\linewidth}>{\raggedright\arraybackslash}p{.36\linewidth}@{}}
\toprule
Observation source & Platforms or source & Quantity read or derived \\
\midrule
\multicolumn{3}{@{}l}{\textbf{Microwave sounders} (all channels available in the NNJA feeds)}\\
ATMS & Suomi NPP, NOAA-20/21 & Antenna temperature \\
AMSU-A & NOAA-15--19, MetOp-A/B/C & Brightness temperature for NOAA-15/16\textsuperscript{*} and antenna temperature for other platforms \\
AMSU-B & NOAA-15--17 & Antenna temperature \\
MHS & NOAA-18/19, MetOp-A/B/C & Antenna temperature \\
\addlinespace[3pt]
\multicolumn{3}{@{}l}{\textbf{Infrared sounders} (32 selected channels per instrument)}\\
AIRS & Aqua & Brightness temperature \\
IASI & MetOp-A/B/C & Spectral radiance converted to brightness temperature \\
CrIS & Suomi NPP, NOAA-20/21 & Spectral radiance converted to brightness temperature \\
\addlinespace[3pt]
\multicolumn{3}{@{}l}{\textbf{Conventional PrepBUFR}}\\
Sondes and pibals & Radiosondes, dropsondes, pilot balloons & Temperature, humidity, and/or horizontal wind at reported levels \\
Aircraft & AMDAR, ACARS, TAMDAR, other aircraft observations & Temperature, humidity, and horizontal wind as reported \\
Profilers and radar & Wind profilers and NEXRAD VAD & Horizontal wind at reported levels \\
RASS & Radio acoustic sounding systems & Virtual temperature at reported levels \\
Land stations & SYNOP and METAR surface observations & Near-surface temperature, humidity, pressure, and wind where reported \\
Marine stations & Ships and buoys & Near-surface temperature, humidity, pressure, and wind where reported \\
Scatterometers & ASCAT, QuikSCAT, ERS, WindSat & Ocean-surface horizontal wind \\
\addlinespace[3pt]
\multicolumn{3}{@{}l}{\textbf{Separate satellite-derived BUFR streams}}\\
GNSS-RO & COSMIC-1/2, MetOp-A/B/C, CHAMP, GRACE/GRACE-FO, TerraSAR-X, TanDEM-X, PAZ, Spire, PlanetiQ & Bending angle, with pressure coordinate derived from refractivity \\
Atmospheric motion vectors & GOES, Meteosat, GMS/MTSAT/Himawari, INSAT, MODIS, AVHRR, VIIRS, and LEO--GEO composites & Horizontal wind components at producer-assigned pressure \\
\bottomrule
\end{tabular}
\par\vspace{3pt}\begin{minipage}{.92\linewidth}\footnotesize\textsuperscript{*}The NNJA archive contains brightness temperature for NOAA-15/16 AMSU-A. Its \texttt{brightness\_temperature} column holds antenna temperature for other AMSU-A, AMSU-B, and MHS platforms. HealDA v2 uses these values without further antenna correction.\end{minipage}
\end{table}

For all satellite sounders, the loader retains each footprint's position, observation time, platform, scan geometry, and solar geometry. It maps longitude from $[-180,180]$ to $[0,360]$ and gives satellite zenith angle a sign according to scan side.

\paragraph{Microwave sounders.}
We use all channels from ATMS, AMSU-A/B, and MHS that are available in the NNJA feeds, taking their archived antenna or brightness temperatures without further antenna correction.

\paragraph{Infrared sounders.}
We start from the NCEP channel subset carried in the NNJA BUFR feeds, not the instruments' full channel sets. Like FuXiWeather2, we thin these channels while retaining sensitivity across atmospheric layers \citep{xu2026fuxiweather2}. We select 32 channels per infrared instrument: 19 temperature-sounding, 9 humidity-sounding, and 4 window channels. Temperature candidates lie at 650--770~cm$^{-1}$ and humidity candidates at 1210--2020~cm$^{-1}$. We calculate CRTM Jacobians \citep{johnson2023crtm} for a clear-sky U.S. Standard Atmosphere at nadir over land, with surface temperature 288~K and emissivity 0.98. For each channel, we locate the peak absolute response between 20 and 1000 hPa for $\partial T_b/\partial T_{\rm air}$ or $q_v\,\partial T_b/\partial q_v=\partial T_b/\partial\ln q_v$, where $T_{\rm air}$ is air temperature and $q_v$ is water-vapor mixing ratio. We keep one representative per 20-hPa peak-pressure bin, start with the uppermost and lowermost peaks, and add channels whose peaks are farthest from those already selected. The window channels are nearest 830, 900, 943.25, and 1115~cm$^{-1}$.

\begin{table}[!t]
\centering
\caption{Infrared channels used by HealDA v2. Numbers are instrument channel IDs.}
\label{tab:ir-channels}
\footnotesize
\begin{tabular}{@{}p{.12\linewidth}p{.83\linewidth}@{}}
\toprule
Instrument & Selected channel IDs \\
\midrule
\multicolumn{2}{@{}l}{\textbf{Temperature sounding (19 per instrument)}} \\
AIRS & 7, 16, 162, 168, 169, 174, 186, 190, 198, 215, 216, 226, 232, 252, 261, 272, 295, 321, 355 \\
IASI & 74, 179, 199, 219, 232, 236, 249, 252, 265, 306, 345, 375, 379, 381, 383, 401, 410, 416, 432 \\
CrIS & 53, 67, 80, 85, 87, 90, 94, 99, 101, 102, 104, 118, 127, 132, 134, 150, 151, 157, 164 \\
\addlinespace[2pt]
\midrule
\multicolumn{2}{@{}l}{\textbf{Humidity sounding (9 per instrument)}} \\
AIRS & 1266, 1382, 1500, 1519, 1583, 1674, 1694, 1740, 1766 \\
IASI & 2958, 3049, 3178, 3575, 3599, 4059, 4849, 5381, 5403 \\
CrIS & 718, 906, 908, 1022, 1030, 1053, 1112, 1473, 1570 \\
\addlinespace[2pt]
\midrule
\multicolumn{2}{@{}l}{\textbf{Window (4 per instrument)}} \\
AIRS & 528, 787, 870, 1221 \\
IASI & 739, 1027, 1194, 1884 \\
CrIS & 291, 400, 470, 713 \\
\bottomrule
\end{tabular}
\end{table}

AIRS arrives as brightness temperature. Archived IASI and CrIS spectral radiances are converted to brightness temperature by monochromatic Planck inversion using each channel's wavenumber and CODATA 2018 constants \citep{tiesinga2021codata2018}.

\paragraph{Upper-air in situ observations.}
PrepBUFR provides radiosonde temperature and humidity (type 120), radiosonde and pibal winds (types 220/221), dropsondes, aircraft observations including AMDAR/ACARS/TAMDAR, wind profilers, NEXRAD VAD winds, and RASS. These supply measured thermodynamic or wind values at reported levels. Pressure is read from the PrepBUFR $\mathrm{POB}$ field and height from $\mathrm{ZOB}$ where available. Radiosonde positions and times follow the observations along the balloon trajectory, using the drifted locations and times rather than assigning every level the launch-header coordinates. Radiosonde and pibal winds (types 220/221) without $\mathrm{ZOB}$ receive a standard-atmosphere height derived from $\mathrm{POB}$.

During 2026, we found that the initial NNJA copies of NCEP GDAS PrepBUFR contained far fewer radiosonde temperature and humidity observations than NOAA's later updates to the archive. The August--September cycles had not yet been updated when we prepared the analysis inputs, so we replaced their radiosonde BUFR messages (category 102) with those from NSF NCAR GDEX d337000's PREPNR daily archive, a separate public holding of NCEP GDAS PrepBUFR \citep{ncarDs337}. We replaced only category-102 messages. All other observation categories in these cycles remain from NNJA.

\paragraph{Surface and marine observations.}
The PrepBUFR selection includes land stations, ships, buoys, surface pressure, and scatterometer winds from ASCAT, QuikSCAT, ERS, and WindSat. Surface wind types 280/281/287 receive station-elevation-plus-10-m height. Scatterometer winds receive 10 m. We omit type 282 (ATLAS buoy winds) and type 284 (surface winds without reported station pressure) as PrepBUFR assigns type 282 a fixed 1013 hPa pressure and computes type 284 station pressure from reported mean sea-level pressure and elevation \citep{ncepPrepbufrTypes}.

\paragraph{GNSS radio occultation.}
We use GNSS-RO observations from all missions in the NNJA archive. The primary observation value is the bending angle at the reported impact height. Each occultation also needs pressure for its model-facing vertical coordinate. We derive it from that occultation's refractivity profile. We obtain dry pressure by hydrostatically integrating each occultation's refractivity profile under the dry-air assumption \citep[Section~5.6.3]{romSafRoppPreprocessor2025}. Below 5 km impact height, we blend 80\% pressure from the U.S. Standard Atmosphere \citep{usStandardAtmosphere1976} with 20\% dry pressure to reduce the high bias of dry pressure in moist air. At and above 5 km, we use dry pressure alone. We selected the cutoff and blend weights by comparing the resulting pressures with GSI diagnostics on 2022 data.

\paragraph{Satellite winds.}
Atmospheric motion vectors come from two NNJA BUFR streams: the historical \texttt{merged} stream reprocessed by EUMETSAT \citep{eumetsatAmvCdr} through 2019 and NCEP's \texttt{satwnd} dump from 2020 onward. We decode both into a dedicated archive and exclude their PrepBUFR copies to avoid duplicates. We retain all satellite sources summarized in Table~\ref{tab:obs-inventory}. The loader maps the producer-assigned pressure to a nonnegative height using the US Standard Atmosphere 1976 \citep{usStandardAtmosphere1976}.

At the time of evaluation, some late-2026 satellite data were still missing from NNJA. We filled these gaps with NCEP GDAS satellite BUFR files from NSF NCAR's Geoscience Data Exchange (GDEX, dataset d735000) \citep{ncarDs735}. This covered ATMS, MHS, IASI and CrIS from 27 October through 23 November 2026, plus those four streams and GNSS-RO at 06, 12 and 18 UTC on 14 October. In comparisons of cycles available from both archives, we found that the data was generally identical.

\subsection{Screening, thinning, and augmentation}
We prepare training observations with source-specific validity checks and thinning to remove invalid measurements and control input density. Observation dropout provides additional regularization during training (Appendix~\ref{app:training-config}).

The validity checks reject nonfinite observation values and values outside each channel's broad physical range. Conventional and GNSS-RO observations also need a height in 0--60 km and a pressure in 1--1100 hPa; the GNSS-RO lower pressure bound is 0.5 hPa. The PrepBUFR original-event quality mark must be $\leq3$. Observations still lacking a valid height or pressure after the coordinate construction above are dropped.

Satellite winds use a separate thinning rule. Each 3-hour archive window is thinned independently. Within each combination of an HPX64 cell, nearest of the 13 model pressure levels, 2-hour time bin, and observation type, the loader keeps the wind nearest the window time.

We use scan-edge screening following the approach in GSI \citep{noaaGsiCode}. Our retained scan positions are ATMS 7--90 of 96, AMSU-A 4--27 of 30, MHS 10--81 of 90, IASI 5--56 of 60, and all 30 CrIS fields of regard. The first four limits exclude the most oblique views. At these angles, the path through the atmosphere is longer, and the air sampled aloft is farther from the reported surface location \citep{bormann2016slant}. The area seen on the ground also becomes larger and elongated: for IASI, the footprint grows from 12 km across at nadir to about $39\times20$ km at the scan edge \citep{eumetsat2017iasi}. Multiple sounder footprints can fall within one thinning cell, especially where swaths overlap. Screening first limits the candidates for the density cap below to less oblique, more spatially localized views.

After scan screening, HealDA v2 caps satellite-sounder density at one footprint per sensor, platform, HPX128 cell, and 3-hour archive subwindow. It selects the candidate with the lowest fixed-seed hash (seed 0), giving a reproducible pseudo-random choice. A 6-hour frame can therefore retain two sounder footprints per sensor, platform, and thinning cell. We use this simple random selection without averaging footprints (superobbing) or assigning a quality ranking.

\paragraph{Additional quality control at inference.}
At inference, we apply stricter quality control to exclude satellite measurements flagged as poor quality by their providers. This uses CrIS scan/FOV flags, IASI summary-quality flags, and ATMS scan/granule/channel flags where available. Instrument performance can also change after the training period, so dated channel denials exclude known degraded AMSU-A channels: MetOp-B channels 3 and 6 from 1 January 2025, MetOp-C channel 4 from 16 March 2026 at 03 UTC, and MetOp-B channel 9 from 18 March 2026 at 21 UTC to 24 March 2026 at 00 UTC.

\section{Output and conditioning fields}\label{app:fields}
\begin{table}[H]
\centering
\caption{Fields predicted by HealDA v1 and v2. Parentheses give ECMWF/ERA5 short names \citep{ecmwfEra5Documentation}. The 13 standard pressure levels are 50, 100, 150, 200, 250, 300, 400, 500, 600, 700, 850, 925, and 1000 hPa.}
\label{tab:channels}
\small
\begin{tabular}{@{}>{\raggedright\arraybackslash}p{.19\linewidth}>{\raggedright\arraybackslash}p{.62\linewidth}rr@{}}
\toprule
Field group & Fields (ECMWF short names) & v1 & v2 \\
\midrule
\multicolumn{4}{@{}l}{\itshape Pressure-level fields} \\
Core fields & \texttt{u, v, t, q, z} at each of 13 pressure levels & 65 & 65 \\
Vertical velocity & \texttt{w} at each of 13 pressure levels & -- & 13 \\
10 hPa & \texttt{u, v, t, z} & -- & 4 \\
\addlinespace[3pt]
\multicolumn{4}{@{}l}{\itshape Two-dimensional fields} \\
Column water & Total column water vapour (\texttt{tcwv}) and total column water (\texttt{tcw}) & 1 & 2 \\
Temperature and pressure & 2 m temperature (\texttt{2t}) and mean sea-level pressure (\texttt{msl}) & 2 & 2 \\
Winds & Zonal and meridional winds at 10 m (\texttt{10u}, \texttt{10v}) and 100 m (\texttt{100u}, \texttt{100v}) & 4 & 4 \\
Ocean & Sea-surface temperature (\texttt{sst}) and sea ice area fraction (\texttt{ci}) & 2 & 2 \\
Near surface & Surface pressure (\texttt{sp}), 2 m dewpoint temperature (\texttt{2d}), and skin temperature (\texttt{skt}) & -- & 3 \\
Cloud & Total, low, medium, and high cloud cover (\texttt{tcc}, \texttt{lcc}, \texttt{mcc}, \texttt{hcc}) & -- & 4 \\
Land and snow & Soil temperature levels 1--2 (\texttt{stl1}, \texttt{stl2}), volumetric soil water layers 1--2 (\texttt{swvl1}, \texttt{swvl2}), and snow depth (\texttt{sd}) & -- & 5 \\
\midrule
\textbf{Total} & \textbf{Output channels} & \textbf{74} & \textbf{104} \\
\bottomrule
\end{tabular}
\end{table}

\begin{table}[!b]
\centering
\caption{Auxiliary conditioning fields in HealDA v2. These 76 channels are inputs to both the HPX256 patch embedding and the $0.25^\circ$ mesh-to-grid decoder.}
\label{tab:conditioning}
\begingroup
\renewcommand{\arraystretch}{1.12}
\begin{tabular}{@{}p{.25\linewidth}p{.60\linewidth}r@{}}
\toprule
Group & Fields or construction & Channels\\
\midrule
Surface and land & Orography (\texttt{orog}) and land fraction (\texttt{lsm}) & 2\\
Subgrid orography & Standard deviation (\texttt{sdor}), slope (\texttt{slor}), anisotropy (\texttt{isor}), and filtered standard deviation (\texttt{sdfor}) & 4\\
Terrain orientation & Sine and cosine of subgrid-orography angle (\texttt{anor}) & 2\\
Local solar time & Sine and cosine of harmonics 1--16 of the local daily phase & 32\\
Day of year & Sine and cosine of harmonics 1--16 of the annual phase & 32\\
Position & Unit-sphere Cartesian coordinates & 3\\
Solar illumination & Cosine of solar zenith angle at the frame time & 1\\
\midrule
\textbf{Total} & & \textbf{76}\\
\bottomrule
\end{tabular}
\endgroup
\end{table}

\begin{samepage}
All fields except total column water (\texttt{tcw}) are predicted as full-state values. Total column water comprises water vapour (\texttt{tcwv}) and a much smaller contribution from cloud liquid, cloud ice, rain and snow \citep{ecmwfIfsPhysical2017}. We therefore predict the non-vapour residual, \texttt{tcw}$-$\texttt{tcwv}, using its own mean and standard deviation for z-score normalization. At inference, we recover \texttt{tcw} by adding the predicted \texttt{tcwv} to the denormalized residual. We also mask each field outside its valid domain, such as sea-surface temperature over land. (Section~\ref{sec:training}). Table~\ref{tab:conditioning} lists the 76 auxiliary channels used to initialize the spatial latents and condition the output decoder.

\end{samepage}

\section{Training configuration and channel weights}\label{app:training-config}
\begin{table}[H]
\centering
\caption{HealDA v2 training settings.}
\label{tab:training}
\begingroup
\renewcommand{\arraystretch}{1.12}
\begin{tabular}{@{}p{.33\linewidth}p{.61\linewidth}@{}}
\toprule
\textbf{Setting} & \textbf{Value} \\
\midrule
\multicolumn{2}{@{}l}{\textit{Data and hardware}} \\
Training years & 2000--2021 and 2023--2024 \\
Batch size & 4 \\
Accelerators & 32 GB300 GPUs (8 nodes) \\
Training wall-clock time & 2.25 days (72 B300 GPU-days) \\
Epochs & $\sim$33 \\
Training memory & $\sim$150 GB per GPU \\
Precision & bfloat16 mixed precision \\
\addlinespace[4pt]
\multicolumn{2}{@{}l}{\textit{Optimization}} \\
Optimizer & NorMuon ($\mu=0.95$, $\beta_2=0.95$) and AdamW ($\beta_1=0.9$, $\beta_2=0.95$, $\epsilon=10^{-8}$) \\
Weight decay & NorMuon: 0.01 (cautious). AdamW: 0.05 (0 for scalars and vectors) \\
Peak learning rate & NorMuon: $10^{-2}$ before shape scaling. AdamW: $2\times10^{-4}$ \\
Learning-rate schedule & Linear warmup for 10k samples, constant rate for $\sim$1M samples, then a 15\% cooldown ($\sim$150k samples) \\
Training samples & $\sim$1.16M \\
Gradient clipping & Maximum norm decreases linearly from 1.0 to 0.025 over the first 50,000 samples, then stays at 0.025 \\
\addlinespace[4pt]
\multicolumn{2}{@{}l}{\textit{Loss and regularization}} \\
Loss function & Huber loss ($\delta=0.1$) \\
Loss weighting & Equal frame weights, cosine latitude weighting, channel weights, valid-domain masking \\
Drop path & 0 in blocks 1--4 and 0.1818 in blocks 5--18 \\
Observation augmentation & Wind and channel dropout (described below) \\
\bottomrule
\end{tabular}
\endgroup
\end{table}

We use the NorMuon implementation in Microsoft's Dion library \citep{microsoftDion}. We apply NorMuon on two-dimensional weights in the transformer blocks if both dimensions are at least 256, excluding the adaptive layer-normalization modulation projections. AdamW updates all remaining parameters. NorMuon uses Nesterov momentum, Polar Express orthogonalization \citep{amsel2025polar}, and cautious weight decay \citep{chen2025cautious}. We orthogonalize the query, key and value blocks of a fused projection separately \citep{jordan2024muon}, and scale the learning rate for each matrix by $\sqrt{d_{\mathrm{out}}/d_{\mathrm{in}}}$ using Dion's spectral-norm adjustment.

Spatial and temporal self-attention projections and feedforward weights use orthogonal initialization, with gain $\sqrt{d_{\mathrm{out}}/d_{\mathrm{in}}}$ for each matrix or QKV block. The adaptive layer normalization (adaLN) modulation projections are zero-initialized \citep{peebles2023dit}. Observation cross-attention retains its default initialization.

Both optimizers use a warmup--stable--decay schedule \citep{hu2024minicpm}. The cooldown spans 15\% of the pre-cooldown sample count and multiplies each group's peak learning rate by $\max(0.01,1-\sqrt{p})$, where $p$ is the fraction of the cooldown completed. The $1-\sqrt{p}$ decay follows \citet{hagele2024scaling}.

We find that the NorMuon recipe substantially improves sample efficiency, reduces validation loss by 5--10\%, and improves downstream forecast skill by $\sim$2 hours of lead time. In development runs, it reached comparable skill to our AdamW-only checkpoint after only $\sim$300k training samples, roughly one-eighth as many. Continued training further improved skill, so we trained to $\sim$1M samples before the cooldown.

We also apply dropout to some observation streams during training. We randomly drop 50\% of atmospheric motion vector, ASCAT and aircraft wind reports. For channels 3 and 6 of MetOp-B AMSU-A, we drop each observation with 20\% probability.

For training stability, we found it important to leave drop path \citep{huang2016stochasticdepth} off in the first four blocks. We apply it with probability 0.1818 in each of blocks 5--18. Model-parallel GPUs sample their drop-path masks independently. For spatial and observation attention and the feedforward MLP, each GPU holds one frame, so different frames receive independent masks. During temporal attention, each mask is shared across the eight frames on one GPU's spatial shard and can differ between shards.

Channel weights were tuned empirically to roughly equalize each channel's contribution to the loss, after an initial run with uniform weighting. Per-channel diagnostics showed that $W$, upper-level $Q$, and cloud cover dominated the unweighted loss relative to $T$ and $Z$. The train--validation gap was also most pronounced at the 50--100 hPa levels. We therefore increased the relative weights of $T$ and $Z$ and reduced those of $W$, stratospheric fields, cloud fields, and selected two-dimensional fields. In development comparisons, this weighting reduced tropospheric analysis error against ERA5, with a small increase at stratospheric levels. We retained it to favor tropospheric accuracy. Figure~\ref{fig:channel-weights} shows the final factors.

\begin{figure}[H]
\centering
\resizebox{\textwidth}{!}{\begin{tikzpicture}[font=\small]
  \newcommand{\weightcell}[3]{%
    \pgfmathtruncatemacro{\shade}{6+70*(ln(#3)-ln(0.025))/(ln(3)-ln(0.025))}%
    \ifnum\shade>52 \def\weightink{white}\else\def\weightink{black}\fi%
    \node[draw=black!22,fill=blue!\shade,minimum width=.81cm,
          minimum height=.43cm,inner sep=0pt,font=\scriptsize,text=\weightink]
          at ({1.65+.91*#1},#2) {#3};%
  }
  \newcommand{\weightrow}[5]{%
    \pgfmathsetmacro{\yy}{-1.14-.51*#1}%
    \node[anchor=east] at (1.10,\yy) {#2};%
    \foreach \i in {0,...,8}{\weightcell{\i}{\yy}{#3}}%
    \foreach \i in {9,...,12}{\weightcell{\i}{\yy}{#4}}%
    \ifnum#1<3 \weightcell{13}{\yy}{#5}%
    \else \node[text=black!55] at ({1.65+.91*13},\yy) {---};\fi%
  }

  \node[anchor=west,font=\bfseries\small] at (0,0) {Pressure-level fields};
  \node[anchor=east,text=black!65,font=\footnotesize] at (14.0,0)
    {variable weight $\times$ pressure factors};
  \node[anchor=east,font=\footnotesize] at (1.10,-.55) {Pressure (hPa)};
  \foreach \lev [count=\i from 0] in
    {1000,925,850,700,600,500,400,300,250,200,150,100,50,10}{%
    \node[font=\scriptsize] at ({1.65+.91*\i},-.55) {\lev};%
  }
  \draw[black!45] (0,-.82)--(14.05,-.82);

  \weightrow{0}{$U,V$}{1.00}{0.50}{0.05}
  \weightrow{1}{$T$}{1.50}{0.75}{0.075}
  \weightrow{2}{$Z$}{3.00}{1.50}{0.15}
  \weightrow{3}{$Q$}{1.00}{0.25}{0.00}
  \weightrow{4}{$W$}{0.10}{0.025}{0.00}
  \draw[red!70!black,line width=.8pt] (9.385,-.82)--(9.385,-3.45);
  \draw[red!70!black,line width=.8pt] (13.025,-.82)--(13.025,-3.45);
  \draw[black!45] (0,-3.45)--(14.05,-3.45);

  \node[anchor=west,font=\bfseries\small] at (0,-3.82)
    {Two-dimensional fields};
  \draw[black!35] (0,-4.08)--(14.05,-4.08);

  \node[anchor=west,font=\footnotesize] at (.05,-4.48)
    {\textbf{1.00}\quad\texttt{tcwv, 2t, msl, 10u, 10v, 100u, 100v, sp, 2d, skt, stl1}};
  \node[anchor=west,font=\footnotesize] at (.05,-4.94)
    {\textbf{0.50}\quad\texttt{sst, ci, stl2, sd}};
  \node[anchor=west,font=\footnotesize] at (5.10,-4.94)
    {\textbf{0.25}\quad\texttt{swvl1, swvl2}};
  \node[anchor=west,font=\footnotesize] at (10.15,-4.94)
    {\textbf{0.14}\quad\texttt{tcc}};
  \node[anchor=west,font=\footnotesize] at (.05,-5.40)
    {\textbf{0.10}\quad\texttt{tcw}};
  \node[anchor=west,font=\footnotesize] at (5.10,-5.40)
    {\textbf{0.07}\quad\texttt{lcc, mcc, hcc}};
  \draw[black!45] (0,-5.66)--(14.05,-5.66);
\end{tikzpicture}}
\caption{HealDA v2 channel weights. Every pressure level is shown in hPa. Cell values are the products of the variable and pressure factors, before mean-one normalization. Darker blue denotes a larger value on a log color scale.}
\label{fig:channel-weights}
\end{figure}

\section{Custom kernels for efficient training}\label{app:implementation}
At HealDA v2's observation counts, materializing intermediate tensors for tokenization and attention increases GPU memory use and data movement. We use fused kernels to reduce this overhead.

We pack observations by batch, frame, and HEALPix NEST order, with prefix offsets identifying the variable-length observation sets. A Triton \citep{tillet2019triton} kernel computes the FiLM-conditioned observation tokens once per forward pass, and all transformer blocks reuse them. For observation cross-attention, a CuTe DSL \citep{nvidiaCuteDsl} kernel fuses key and value projection with attention. This avoids materializing the projected observation keys and values or a dense attention matrix in each block.

A separate CuTe DSL kernel implements causal temporal attention (Eq.~\ref{eq:temporal}), optimized for the short eight-frame sequences. The kernels are available with the model code \citep{healdaCode}.

\section{Verification details and additional results}\label{app:verification-detail}
\subsection{Reference analyses}\label{app:reference-analyses}
ERA5 is ECMWF's global reanalysis, produced with the fixed IFS Cycle 41r2 data-assimilation system \citep{hersbach2020era5}. We use its $0.25^\circ$ fields. Section~\ref{sec:analysis-timing} describes the ERA5 windows and their implications for the forecast comparisons.

ECMWF describes the operational IFS as using 12-hour long-window 4D-Var assimilation and an 8-hour early-delivery configuration, with flow-dependent background-error estimates from a 50-member Ensemble of Data Assimilations (EDA) \citep{dahoui2025ifsConfiguration}. The long-window system supplies backgrounds for early delivery, while continuous DA incorporates newly arriving observations between successive 4D-Var outer loops \citep{lean2019continuousDA}.

The analysis valid time precedes its operational availability. In ECMWF's Cy49r1 schedule diagram for 00/12 UTC, early-delivery assimilation begins 4 hours after the valid time and runs for $\sim$1 hour before the control forecast starts, accepting observation arrivals until $+4$ hours 25 minutes \citep{ecmwfAnalysisCyclingGuide}. The standard dissemination schedule lists analysis delivery at $+5$ hours 40 minutes and the first control-forecast fields at $+5$ hours 45 minutes \citep{ecmwfDisseminationSchedule}.

ECMWF now calls the former HRES forecast the IFS medium-range control forecast \citep{ecmwfIfsControlDataset}. We obtain its $0.25^\circ$ step-zero fields (\texttt{type=fc, step=0}) from ECMWF Open Data \citep{ecmwfOpenData} and refer to them as ``IFS control-fc0'' throughout. Most match the IFS analysis, but t2m is rediagnosed from the surface and lowest model level \citep{ecmwfAnalysisFc0Faq}. ERA5 supplies fields absent from the archived IFS output, including sea-surface temperature and, for Aurora, sea ice, snow depth and cloud cover.

\subsection{Gridded scores and experiment samples}\label{app:grid-protocol}
For analysis agreement with ERA5, we report RMSE by field and pressure level over the common 6-hourly analysis sample (Section~\ref{sec:verification}). Scores use cosine-latitude area weighting on the $0.25^\circ$ grid.

FuXiWeather2's public analyses cover July 2023 through June 2024. We reconstruct its specific humidity from relative humidity and temperature using ECMWF's mixed-phase relationship. Below ground, ECMWF holds humidity constant from the lowest model level while extrapolating temperature \citep{ecmwfEra5Documentation}. Reconstructing specific humidity there can therefore introduce differences caused by postprocessing rather than analysis quality. For this comparison, the humidity profile in Figure~\hyperref[fig:analysis-levels]{\ref*{fig:analysis-levels}e} excludes cells where the pressure level is at or below the ERA5 surface, using the same criterion for all three systems. This mask applies only to that profile. The analysis time series, forecast scores and gridded scorecards use unmasked humidity fields.

WeatherNext 2 forecasts use the operational model trained through 2024, which is an ensemble over its four released checkpoints \citep{weathernextRepo}. We draw four members from each checkpoint ($M=16$), and each member keeps the same checkpoint for its whole trajectory. This follows the multi-checkpoint ensemble construction of \citet{alet2025fgn}, who used 14 members per checkpoint. WeatherNext 2 shares its forecasting architecture with WeatherNext Cyclones but uses separately trained weights. We find that WeatherNext 2 achieves lower CRPS than WeatherNext Cyclones, and that sampling across checkpoints improves CRPS relative to sampling from a single checkpoint (not shown).

We retain the fair-CRPS correction for our 16-member comparisons, although WeatherNext 2's fixed allocation of members across checkpoints does not satisfy the independent-sampling assumption underlying its unbiasedness \citep{alet2025fgn}.

For ensemble members $f^{(1)},\ldots,f^{(M)}$ and observation or analysis $y$ at a grid cell, fair CRPS is
\begin{equation}
\mathrm{CRPS}_{\mathrm{fair}}=
\frac{1}{M}\sum_{m=1}^{M}|f^{(m)}-y|
-\frac{1}{M(M-1)}\sum_{m<m'}|f^{(m)}-f^{(m')}|.
\end{equation}
We average this score over the grid with cosine-latitude weights and then over initialization times. Relative differences are $100(S_{\mathrm{IC}}/S_{\mathrm{ERA5\ IC}}-1)$, where $S$ is the pooled score. Negative values favor the alternative initial state. The paired bootstrap described in Section~\ref{sec:verification} applies the same draw of initialization times to all initial-state sources. Each replicate recomputes the scores and their differences; threshold crossings and lead time gained are recomputed from the resampled mean curves. The 2.5th and 97.5th percentiles define the 95\% interval. Scorecard dots mark cells whose interval for the percentage score difference excludes zero.

\subsection{Observation matching, screening and uncertainty}\label{app:obs-protocol}
Following NOAA PSL's \texttt{eagle-tools} \citep{smithEagleTools}, we use NNJA-AI's conventional observations for observation-based verification, including TAC radiosondes, fixed, mobile and BUFR SYNOP reports, and METAR surface reports \citep{nnjaAiData}. We retain finite measurements with missing quality marks or marks $\leq2$. In these NNJA-AI files the available marks are mostly missing or the purge code 14, so they do not replace gross-error screening.

Many NNJA-AI radiosonde soundings for 00/12 UTC are stamped 23/11 UTC in their report headers, and a symmetric $\pm30$-minute window would discard about a quarter of the soundings retained after quality control. We therefore use $[t-90\,\mathrm{min},t+30\,\mathrm{min})$ for both forecasts and reference analyses; surface reports use $[t-30\,\mathrm{min},t+30\,\mathrm{min})$.

We bilinearly interpolate forecasts to the reported station locations, with periodic longitude. We match radiosonde reports to the corresponding mandatory pressure levels in the forecasts, so no vertical interpolation is needed. We use the launch location at all levels because NNJA-AI does not provide per-level positions. Balloon drift can therefore introduce spatial mismatch, and we use the same report locations and levels to verify all forecasts. The NNJA-AI radiosonde verification data have no 600 hPa mandatory reporting level, so that level is omitted from all observation-based profiles and scorecards.

Radiosonde verification uses geopotential height, denoted GH, in metres, whereas the gridded comparisons use geopotential $Z$ in $\mathrm{m^2\,s^{-2}}$. To recover the station's reported geopotential height, we divide NCEP's \texttt{GP10} values by 9.8, undoing the archive encoding. Model geopotential is converted to geopotential height using $g=9.80665\,\mathrm{m\,s^{-2}}$. We convert reported radiosonde dewpoint to specific humidity at each pressure level using the same Magnus formula as \texttt{eagle-tools} \citep{smithEagleTools}. Vector-wind RMSE is
\begin{equation}
\mathrm{RMSE}_{\mathrm{wind}}=
\left[\frac{1}{K}\sum_{o=1}^{K}\bigl((u_o-u_o^{\mathrm{obs}})^2+(v_o-v_o^{\mathrm{obs}})^2\bigr)\right]^{1/2},
\end{equation}
using reports where both components exist. Wind-speed RMSE instead compares the magnitudes of the interpolated wind vectors.

\paragraph{A common gross-error screen.}
For each verification valid time $t$, we form report departures from both ERA5 and IFS control-fc0 using the matching windows defined above. We reject a report only when both departures exceed the applicable field-specific limit. Geopotential-height, temperature and vector-wind limits follow WMO-No.~485 \citep{wmo2023manual}. These decisions are reused across forecast leads and initial-state sources. Wind components are screened together by their vector departure. WMO-No.~485 gives no specific-humidity limits. We set humidity limits at 20 robust standard deviations of the observation-minus-ERA5 departures pooled over January 2025 through September 2026, using the same rule at every pressure level. This is approximately the median multiple represented by the WMO geopotential-height and temperature limits. The robust standard deviation is 1.4826 times the median absolute deviation, and limits are rounded to two significant figures.

The specific-humidity limits are 12, 11, 9.9, 7.2, 3.1, 1.5, 0.56, 0.32, 0.19, 0.070, 0.030 and $0.053\,\mathrm{g\,kg^{-1}}$ at 1000, 925, 850, 700, 500, 400, 300, 250, 200, 150, 100 and 50 hPa, respectively.

For t2m, the screen is 15 K and the elevation-adjusted forecast is $T_{2\mathrm{m}}-0.0065\,\Delta h$, where $\Delta h$ is station elevation minus ERA5 terrain elevation, in metres. We retain $|\Delta h|\leq250$ m. The 10 m vector-wind and wind-speed departure limits are $30\,\mathrm{m\,s^{-1}}$.

\paragraph{Report selection and weighting.}
Forecasts from all initial-state sources are scored against the same observations. At each lead, RMSE pools all retained forecast--report pairs, giving each report equal weight; dense station networks therefore carry more weight in the global score. For each paired bootstrap resample of initialization times (Appendix~\ref{app:grid-protocol}), we recompute RMSE from the resampled squared-error sums and report counts, then calculate its percentage difference from ERA5 initialization.

NNJA-AI verification files are missing on 14 January and 21 October 2025, 3--4 May 2026 and 19--25 July 2026. However, the upstream BUFR observations remain available, so HealDA can still initialize forecasts on these dates for verification against ERA5. From 2 May 2026, the verification day files also end before 21 UTC, reducing the early-launch soundings available for the following 00 UTC verification.

\begingroup
\renewcommand{\topfraction}{0.95}
\renewcommand{\bottomfraction}{0.95}
\renewcommand{\textfraction}{0.05}
\renewcommand{\floatpagefraction}{0.85}
\subsection{Forecasts initialized at 00/12 UTC}\label{app:verification-0012}
Figure~\ref{fig:forecast-relative-0012} shows the CRPS scores of forecasts from 00/12 UTC initialization, verified against ERA5. While the HealDA-initialized forecasts have higher CRPS than ERA5-initialized forecasts for this initialization group, ERA5 has 6 hours of further observation lookahead here (see Section~\ref{sec:analysis-timing}).

\begin{figure}[H]
\centering
\includegraphics[width=.92\textwidth]{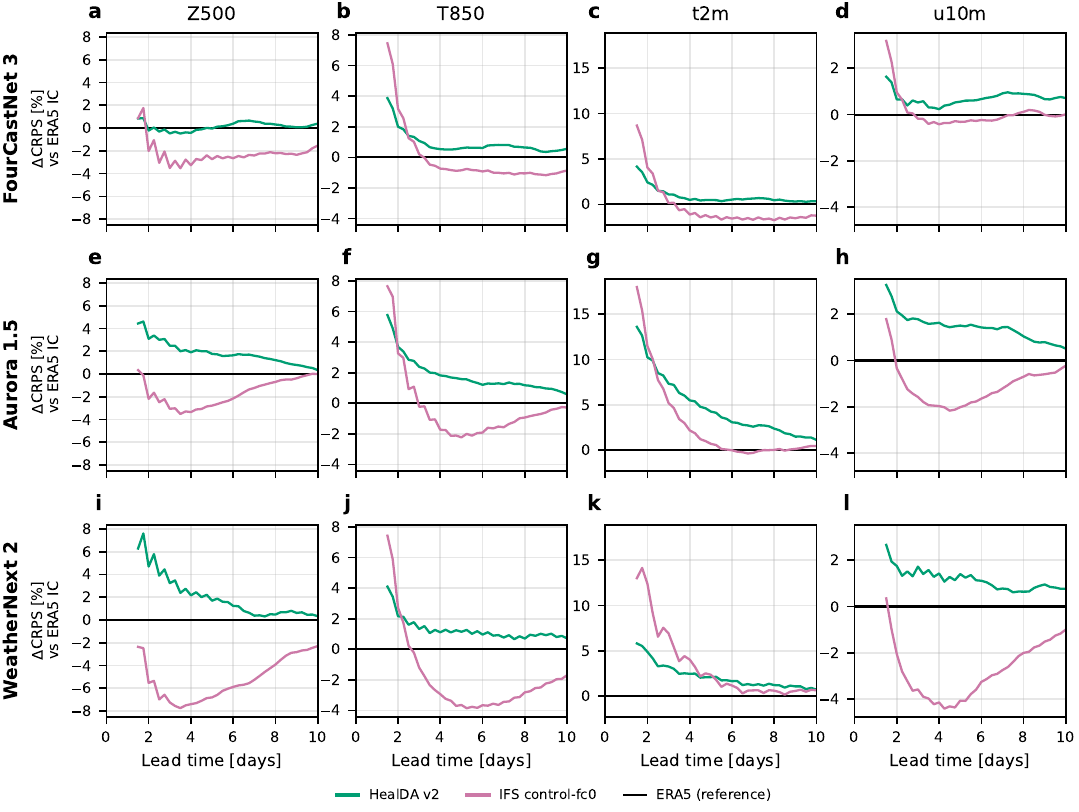}
\caption{Ensemble CRPS differences relative to ERA5 initialization for 16-member, 10-day forecasts initialized at 00/12 UTC during the evaluation period and verified against ERA5. Curves show percentage differences from 36 hours onward; negative values indicate lower CRPS than with ERA5 initialization.}
\label{fig:forecast-relative-0012}
\end{figure}

\subsection{Forecast skill against observations}\label{app:forecast-vs-obs}
We next assess whether the forecast skill seen against ERA5 is also reflected in verification against independent observations. Figure~\ref{fig:obs-forecast} compares deterministic Aurora 1.5 forecasts from 06/18 UTC initializations against radiosondes and surface stations. HealDA v2 gives similar or lower RMSE than ERA5 initialization through much of the 10-day forecast. IFS control-fc0 gives larger improvements for most of these fields, consistent with the gridded forecast verification (Section~\ref{sec:forecast-results}).

The pressure-level scorecards highlight that HealDA's gains generally hold across variables and leads, and are most pronounced for geopotential height (Appendix~\ref{app:obs-scorecards}). Echoing the ERA5-verified results, remaining weaknesses include wind at 50--150 hPa up to day 5. Regional scorecards of the same 10-day forecasts show that these improvements are weakest in the tropics, and strongest in the Arctic (Appendix~\ref{app:robustness}).

\begin{figure}[H]
\centering
\includegraphics[width=.81\textwidth]{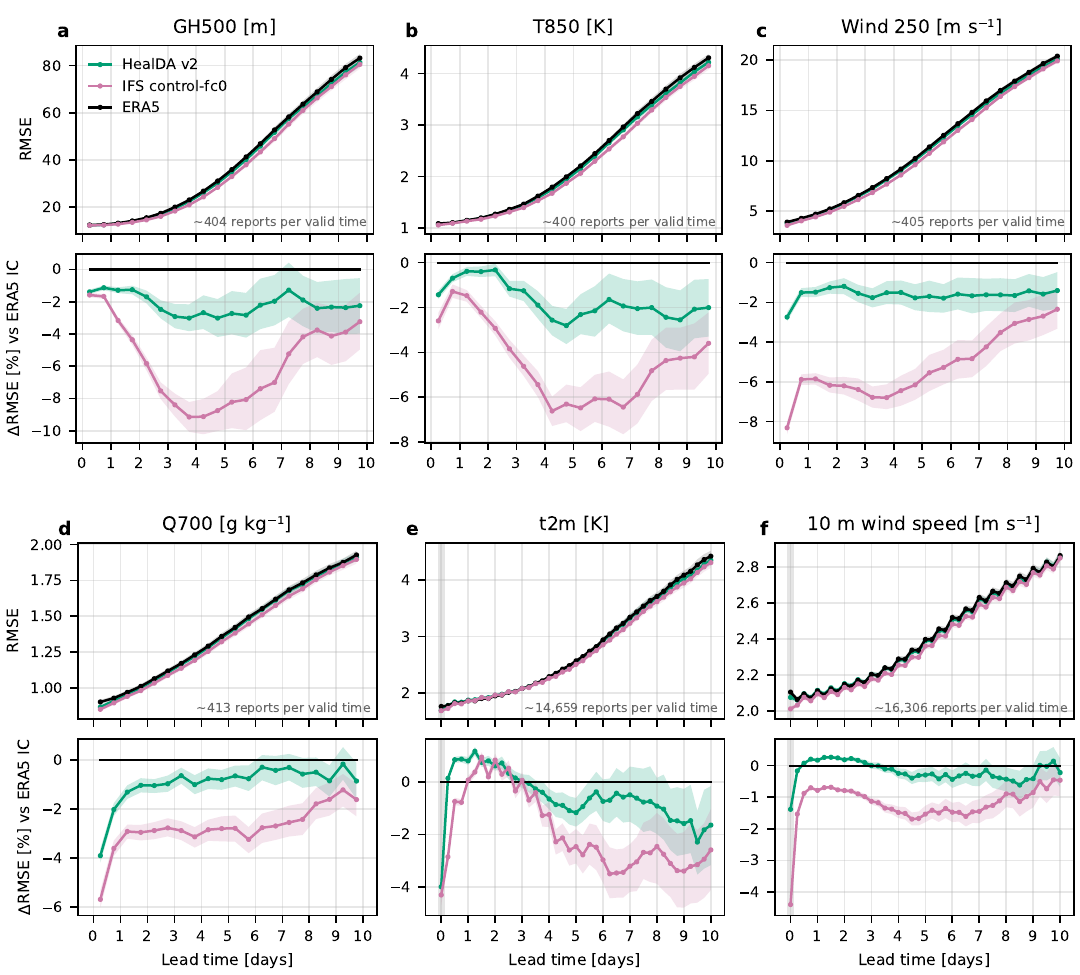}
\caption{Observation verification of 10-day deterministic Aurora 1.5 forecasts initialized at 06/18 UTC from HealDA v2, ERA5 and IFS control-fc0 over the evaluation period. Radiosonde verification begins at 6 hours and uses leads valid at 00/12 UTC; station scores use every 6-hour lead. Bands show 95\% paired bootstrap intervals. Gray shading in the surface panels marks lead-zero fits to assimilated observations. Lower subpanels give percentage RMSE differences from ERA5 initialization.}
\label{fig:obs-forecast}
\end{figure}

\subsection{Full forecast scorecards from 06/18 UTC initializations}
\subsubsection{Verification against ERA5}\label{app:gridded-scorecards}
Relative to ERA5 initialization, HealDA v2 lowers CRPS for several mid-tropospheric geopotential and temperature fields beyond the first day, while stratospheric wind and humidity retain higher errors. Aurora's near-surface temperature penalty persists across leads and motivates the land-field sensitivity test in Appendix~\ref{app:surface-sensitivity}. The Z500 crossing time provides a useful summary of forecast skill, while the full scorecards in Figure~\ref{fig:crps-scorecards} show how the gains vary across variables and lead times.

\begin{figure}[H]
\centering
\includegraphics[width=.98\textwidth]{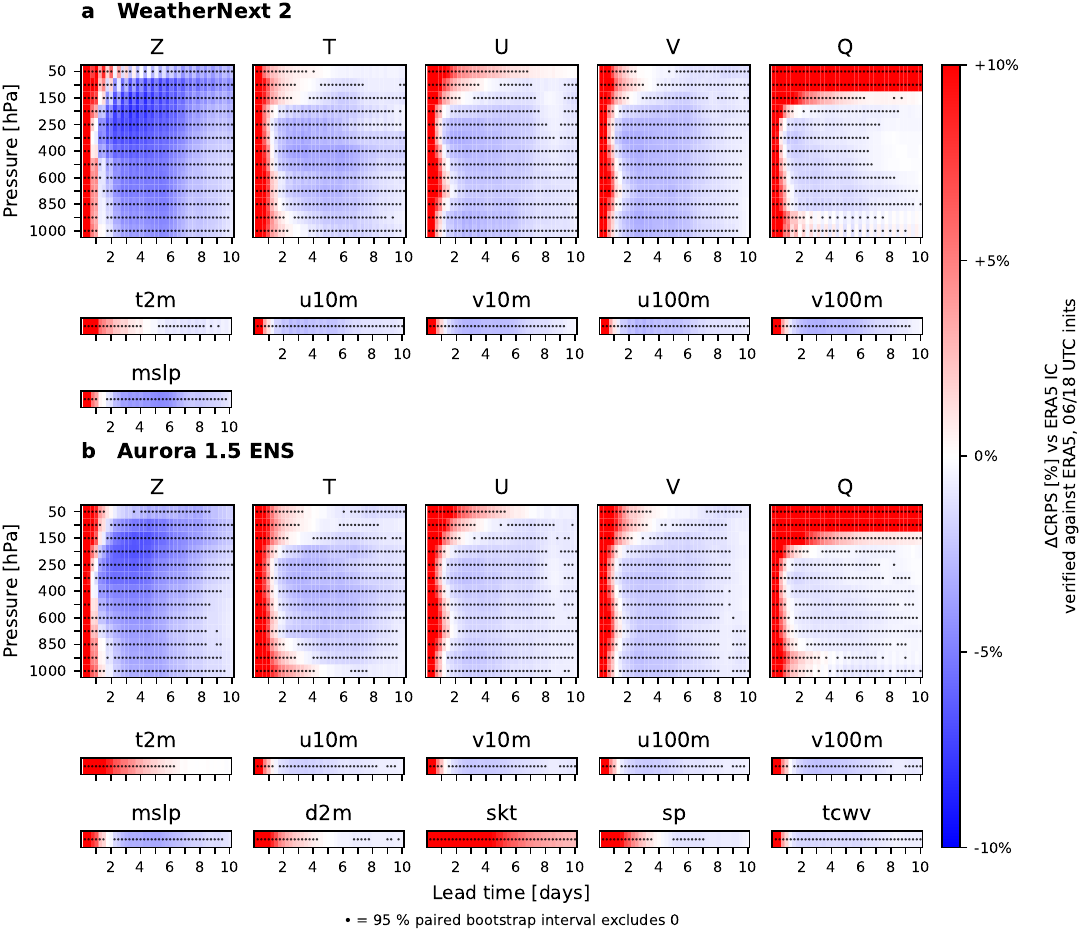}
\caption{Percentage CRPS changes from HealDA v2 relative to ERA5 initialization for 16-member WeatherNext 2 and Aurora 1.5 ENS forecasts initialized at 06/18 UTC, verified against ERA5. Negative values indicate lower CRPS.}
\label{fig:crps-scorecards}
\end{figure}

\subsubsection{Verification against observations}\label{app:obs-scorecards}
The observation scorecard similarly extends the forecast curves in Appendix~\ref{app:forecast-vs-obs} across the verified pressure levels (Figure~\ref{fig:obs-scorecard-healda}). HealDA v2 gives similar or lower geopotential-height, temperature and wind RMSE than ERA5 initialization over much of the troposphere. Stratospheric wind forecasts remain weaker, while humidity results at later leads are mixed. Humidity above 200 hPa is hatched because radiosonde measurement noise is significant at these levels.

\begin{figure}[H]
\centering
\includegraphics[width=.98\textwidth]{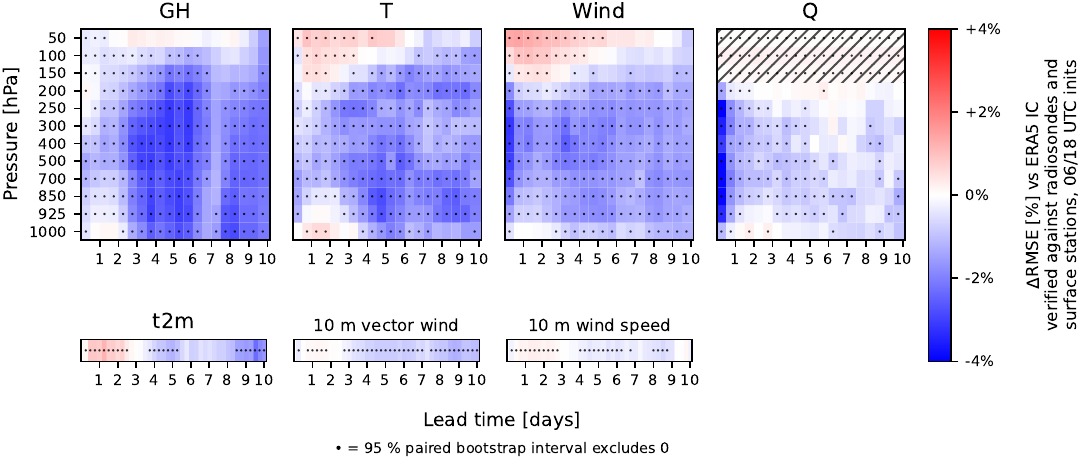}
\caption{Observation-verified Aurora 1.5 forecast RMSE from HealDA v2 relative to ERA5 initialization for 06/18 UTC starts. Upper-air forecasts are verified against radiosondes at 00/12 UTC each day, and surface forecasts against stations at 00/06/12/18 UTC. Hatching marks levels above 200 hPa, where radiosonde humidity measurement noise is significant.}
\label{fig:obs-scorecard-healda}
\end{figure}

\subsection{Regional scores and error time series}\label{app:robustness}
Figure~\ref{fig:obs-regions-healda} compares forecast skill across different regions. Reports are grouped by location, with the tropics spanning $20^\circ$S--$20^\circ$N, the extratropics poleward of $20^\circ$, and the Arctic north of $60^\circ$N. Global scores pool individual reports.
Relative to ERA5 initialization, HealDA v2 gives the largest gains in the Arctic, and smallest in the tropics. However, regional scores can be noisy where they rely on few observations. For example, Australia and New Zealand contribute only $\sim$9 radiosonde reports per synoptic time.

\begin{figure}[H]
\centering
\includegraphics[width=.86\textwidth]{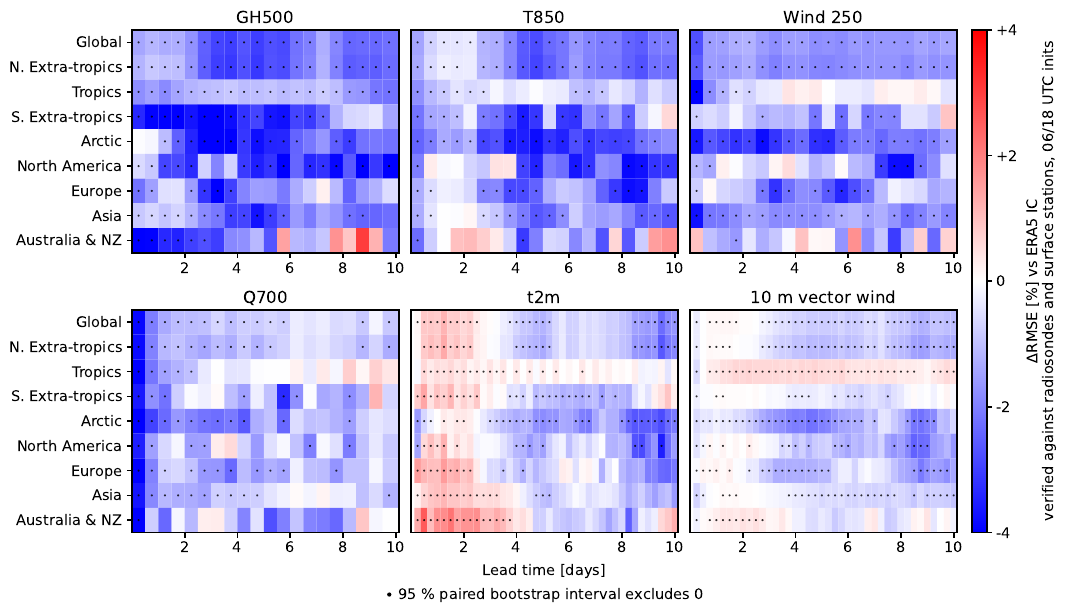}
\caption{Regional observation-verified Aurora 1.5 forecast RMSE from HealDA v2 relative to ERA5 initialization at 06/18 UTC. Upper-air forecasts are verified against radiosondes at 00/12 UTC each day, and surface forecasts against stations at 00/06/12/18 UTC. Wind is vector wind, including the surface-wind score.}
\label{fig:obs-regions-healda}
\end{figure}

Alongside these regional differences, we examine how analysis and short-forecast errors vary over the evaluation period. The analysis time series in Figure~\ref{fig:analysis-time} show that HealDA v2 remains closer to ERA5 than IFS control-fc0 through most of the evaluation period, extending the aggregate comparison in Figure~\ref{fig:analysis-levels} across time. Against observations, short-forecast absolute errors vary strongly with season, while differences between initializations are smaller (Figure~\ref{fig:obs-timeseries-6h}). Q700 and 250 hPa wind improvements persist through much of the period, while for other fields, the scores are more comparable. The increase in IFS control-fc0 Z500 disagreement with ERA5 around May 2026 likely reflects the upgrade to IFS Cycle 50r1 on 12 May 2026 \citep{ecmwfIFS50r1}.

\begin{figure}[H]
\centering
\includegraphics[width=.96\textwidth]{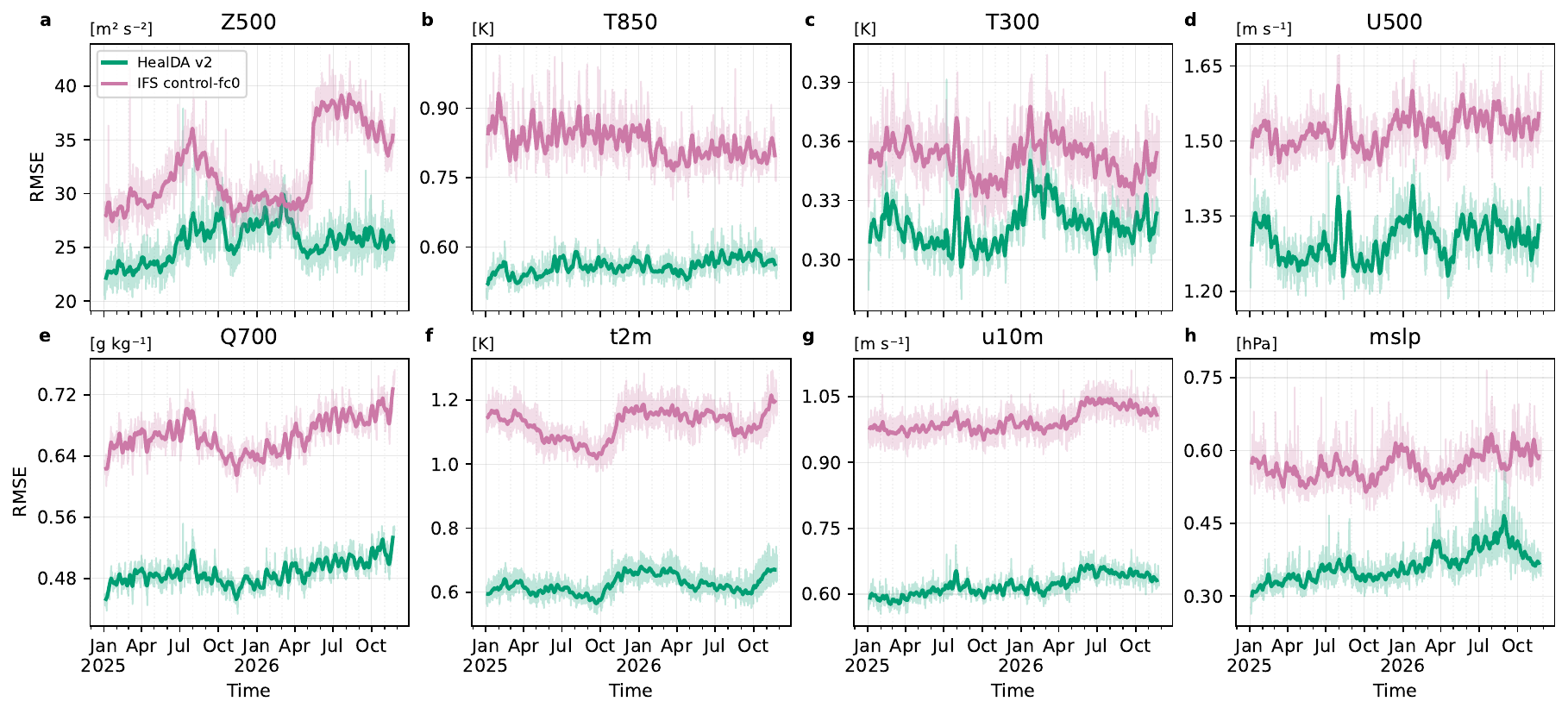}
\caption{Global analysis RMSE against ERA5 from January 2025 to November 2026. Faint curves show individual analysis times; solid curves show centered 7-day means. Q700 uses all grid cells; the below-ground mask is applied only to the profile in Figure~\hyperref[fig:analysis-levels]{\ref*{fig:analysis-levels}e}.}
\label{fig:analysis-time}
\end{figure}

\begin{figure}[H]
\centering
\includegraphics[width=.84\textwidth]{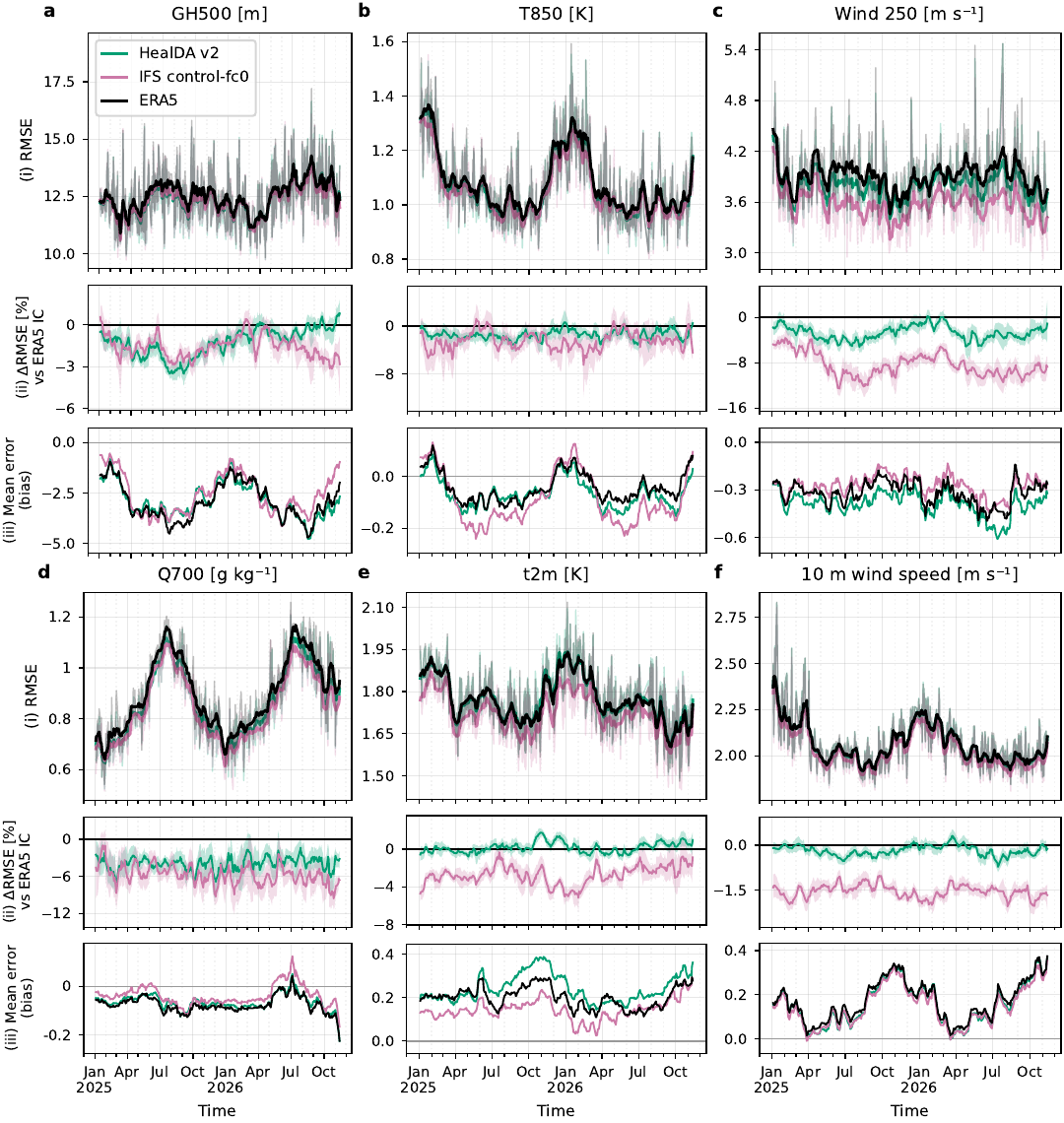}
\caption{Time series of 6-hour deterministic Aurora 1.5 forecast errors from 06/18 UTC initializations, verified at 00/12 UTC. Within each field, rows show (i) RMSE, (ii) its percentage difference from ERA5 initialization, and (iii) mean forecast-minus-observation error. Faint curves show individual initialization times; solid curves pool reports in centered 15-day windows containing at least three initialization days. Shading shows 95\% paired bootstrap intervals within each window. Wind RMSE uses vector error, whereas its mean-error strip uses wind-speed error.}
\label{fig:obs-timeseries-6h}
\end{figure}

\endgroup
\section{Aurora 1.5 sensitivity to land fields}\label{app:surface-sensitivity}
The model-dependent t2m penalty in Section~\ref{sec:forecast-results} raises the question of whether Aurora 1.5 is particularly sensitive to errors in HealDA v2's land fields. We replace snow depth (\texttt{sd}), top-layer soil temperature (\texttt{stl1}) and top-layer soil moisture (\texttt{swvl1}) in HealDA v2 with ERA5 values, leaving every other field unchanged. All four initial-state configurations use deterministic Aurora 1.5 on the same 06/18 UTC initialization times and are verified against ERA5.

\begin{figure}[H]
\centering
\includegraphics[width=.72\textwidth]{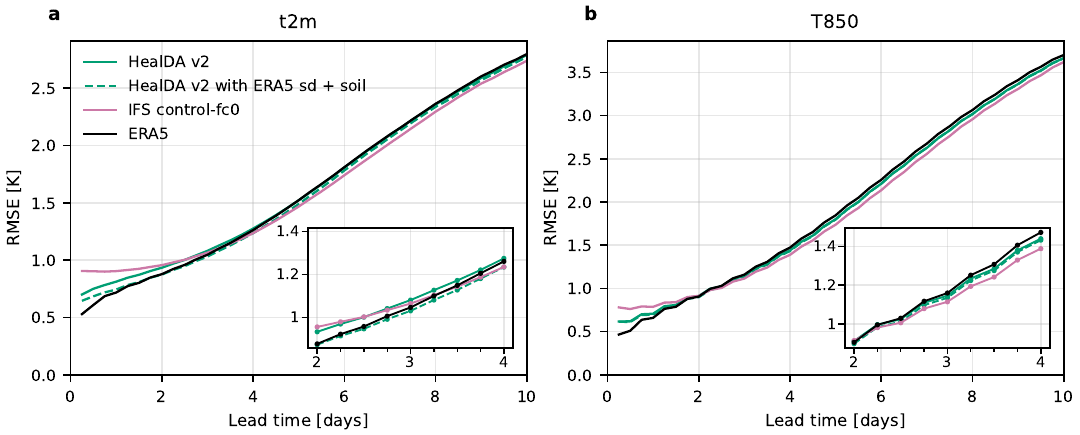}
\caption{Deterministic Aurora 1.5 temperature-forecast RMSE against ERA5 from 06/18 UTC initializations. The additional HealDA v2 configuration replaces only \texttt{sd}, \texttt{stl1} and \texttt{swvl1} with ERA5 values. Insets expand days 2--4.}
\label{fig:surface-substitution}
\end{figure}

In Figure~\ref{fig:surface-substitution}, replacing these fields reduces t2m RMSE against ERA5 and brings the days 2--4 forecasts close to ERA5 initialization, with a smaller effect on T850. This shows that Aurora 1.5's t2m forecasts are sensitive to the initial land state, and that errors in HealDA's snow and soil fields contribute especially to its surface forecast degradation. That penalty is more persistent in Aurora than in FCN3 and WeatherNext 2 (Figure~\ref{fig:surface-curves}), highlighting Aurora's sensitivity to its additional land fields.

\section{Observation history impact on analysis skill}\label{app:time-context}
We supervise all eight frames during training, so a single HealDA v2 model learns to produce analyses with each of the eight observation history lengths, from 6 to 48 hours. To assess the benefit of the full 48-hour history, we use the same trained model to generate eight analyses for each valid time, shifting the input window so that the valid time falls at a different frame position in each window. We compute analysis RMSE against ERA5 for each context length over the same set of valid times.

Most of the improvement in Figure~\ref{fig:time-context} comes from the first 6--12 hours of additional observations. Stratospheric wind fields are particularly sensitive to observation history, showing the largest overall benefit and continuing to improve as the total context extends to 42--48 hours.

\begingroup
\setlength{\intextsep}{4pt}
\begin{figure}[H]
\centering
\includegraphics[width=.47\textwidth]{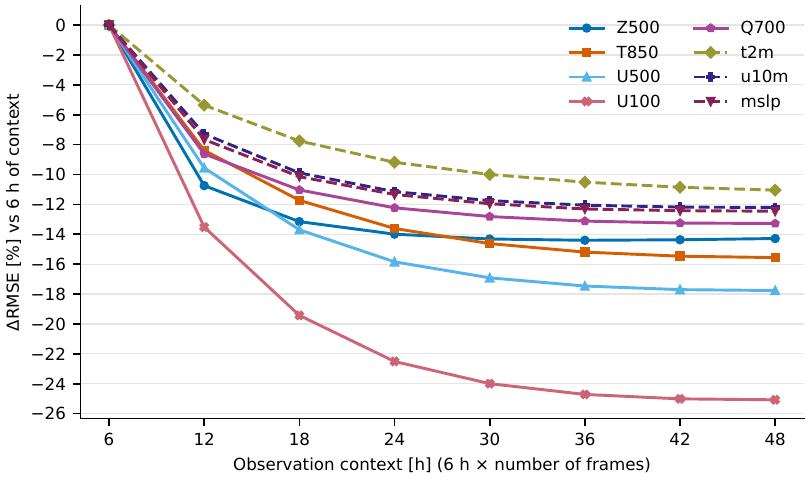}
\caption{Analysis RMSE against ERA5 with 6--48 hours of observation history in the same trained HealDA v2 model. Percentage changes are relative to the 6-hour context, using analyses from the evaluation period at all four synoptic times. Solid curves show pressure-level fields and dashed curves surface fields.}
\label{fig:time-context}
\end{figure}
\endgroup

\clearpage
\section{Spatial analysis example}\label{app:spatial}
\begin{figure}[H]
\centering
\includegraphics[width=\textwidth,height=.78\textheight,keepaspectratio]{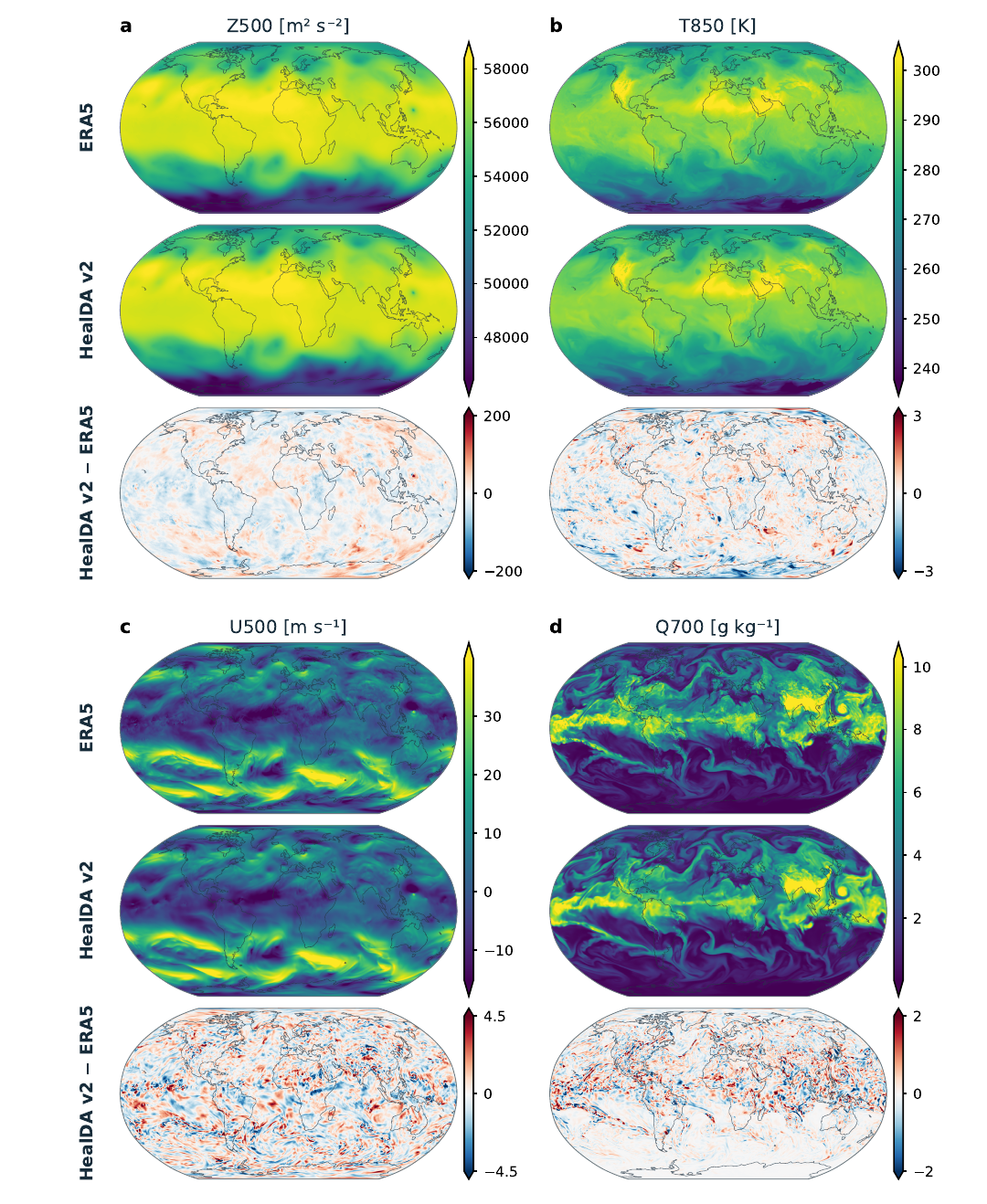}
\caption{Global analyses at 00 UTC on 8 July 2026. Rows show ERA5, HealDA v2, and HealDA v2 minus ERA5. Absolute color limits span the 1st to 99th percentiles of the pooled ERA5 and HealDA v2 values for each field.}
\label{fig:spatial-example}
\end{figure}

Figure~\ref{fig:spatial-example} compares ERA5 and HealDA v2 at 00 UTC on 8 July 2026. HealDA v2 reproduces the large-scale structures in ERA5, with differences in finer spatial detail.

\begingroup
\setlength{\intextsep}{6pt}
\section{Analysis power spectra}\label{app:spectra}
Figure~\ref{fig:analysis-spectra} shows that HealDA v2 analyses have similar power to ERA5 at large scales but generally less power at the smallest scales, consistent with the smoothing expected from a deterministic regression-trained model. IFS control-fc0 retains even more small-scale power than ERA5, as it is regridded from its native $\sim$9 km grid to $0.25^\circ$.

\begin{figure}[H]
\centering
\includegraphics[width=.90\textwidth]{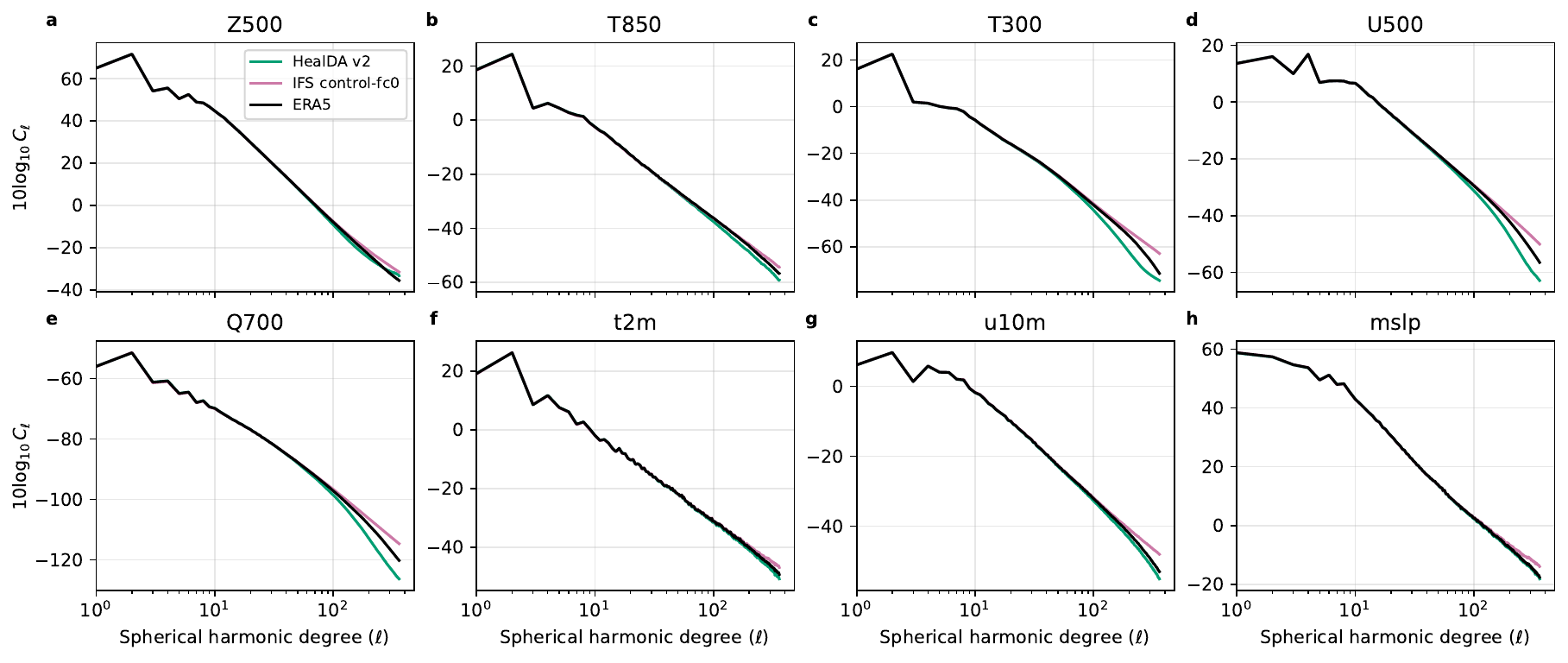}
\caption{Spherical power spectra of HealDA v2, ERA5 and IFS control-fc0 analyses sampled over the evaluation period. Spectra are shown against spherical harmonic degree $\ell$ (large scales on the left, small scales on the right) as $10\log_{10}C_\ell$, where $C_\ell=\frac{1}{2\ell+1}\sum_{m=-\ell}^{\ell}|a_{\ell m}|^2$ and $a_{\ell m}$ are spherical harmonic coefficients. Power is computed for each analysis and then averaged over times.}
\label{fig:analysis-spectra}
\end{figure}

\section{Training and validation curves}\label{app:training-curves}
Figure~\ref{fig:training-curves} shows training and validation RMSE on the final analysis frame. The learning-rate cooldown begins at $\sim$1M samples.

\begin{figure}[H]
\centering
\includegraphics[width=.90\textwidth]{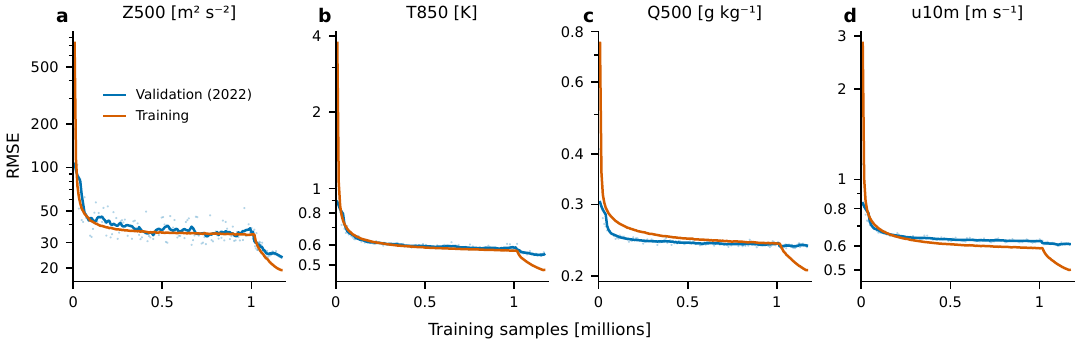}
\caption{Final-frame analysis RMSE against ERA5 for training (orange) and held-out 2022 validation (blue). Dots show individual validation scores. The validation line shows a nine-point running mean.}
\label{fig:training-curves}
\end{figure}
\endgroup

\end{document}